# Quantifying Layered Security Overhead in Explainable Machine Learning Fraud Detection Systems

**Moulay Ali El Idrissi [1], Richard I. Otuka [1], and Augustine O. Nwajana [2,*]**

[1] Department of Computer Science, Nottingham Trent University, Nottingham NG1 4FQ, UK

[2] Dept. of Radio Frequency Engineering, New Model Institute for Technology and Engineering (NMITE), Hereford HR4 9HS, UK

* Correspondence: augustine.nwajana@nmite.ac.uk

**Abstract:** Financial trading platforms must detect fraud in real time, yet every security mechanism on the request path consumes latency budget. Individual overheads for TLS, encrypted database reads, audit-log hashing, and password verification are well characterised; their cumulative cost on a system that also runs an in-line ML detector is not. The benchmark is a web-based trading simulator with four toggleable cryptographic mechanisms and an in-line ML inference stage. For each configuration we report p95 latency, throughput, and resource use under ten concurrent users on commodity hardware and compare three unsupervised detectors on an injected-anomaly benchmark. The fully secured system sustains a p95 of 12ms, 33–46 percent above plain HTTP; the authentication layer carries the entire resolved overhead, while TLS, database encryption, audit hashing, and ML scoring each sit below the 1.44ms measurement floor. Isolation Forest reaches F1=0.72 and AUC-ROC=0.87; the system returned zero failed requests across 18 runs. Measurements, model metrics, labelled dataset, and result figures are captured.

## 1. Introduction

Machine-learning (ML) models have been studied for detecting fraud in financial and capital markets (Hernandez Aros et al., 2024; Lokanan & Sharma, 2022; Yi et al., 2023). Market-abuse surveillance, the narrower task of this chapter, looks for price manipulation and insider dealing in windows of an instrument’s prices and volumes. It has far fewer confirmed cases to learn from than payment fraud (Section 2.1). Unsupervised detectors such as Isolation Forest (Liu et al., 2008) suit scarce labels; with labels, gradient-boosted decision trees (GBDT) can do better (Cao et al., 2019).

The platforms that host such detectors must also encrypt traffic with Transport Layer Security (TLS), encrypt stored data, keep tamper-evident audit records and authenticate users (OWASP Foundation, 2025). The authors’ search (Section 2.6) found no peer-reviewed study that stacks the classical infrastructure controls around an ML scorer and reports their combined request-path cost.

This chapter addresses part of that gap with a purpose-built trading service, v2, the successor of a prototype, v1 (Section 3.10.1). Eleven configurations (Table 3) build the stack up from a bare service (L0) to the full system (L5), whose last layer is a token-revocation lookup. Most steps switch on one control by a flag; one configuration repeats L0 as a control, and one branches off with a second scorer. From the scoring layer upwards every order request waits for the scorer, so its cost lies on the measured path. The scorer is LightGBM (Ke et al., 2017), a GBDT implementation; the branch uses Isolation Forest (IF), the label-free baseline. All latency and capacity measurements of v2 come from one bare-metal server, and detection is judged on synthetic data and on real cryptocurrency pump-and-dump events.

Within that scope, the chapter asks:

(1) At low load, how much latency does each layer add to a request, and which additions fall inside a pre-set equivalence margin of ±0.5 ms?

(2) Under increasing load on one service worker, which layers lower the highest rate at which the 99th-percentile latency (p99) stays at or below 50 ms (Section 3.4.1)?

(3) How well does the in-process scorer’s model type detect injected market-abuse patterns in synthetic data and announced pump-and-dump events in real data, and how faithful are the scorer’s offline per-alert explanations?

For (1), four steps had a cost that the tests separated from zero: scoring, JSON Web Token (JWT) verification, revocation and the TLS handshake (Section 3.5). Every other step of the read and order mixes, across the cryptographic layers (TLS, encryption at rest and audit hashing) and the web-security and authentication stack, passed an equivalence test at ±0.5 ms, a margin wider than the whole read-path stack (Section 3.4.1). The write steps above the scorer were measured with the Isolation Forest in place of LightGBM (Sections 3.4 and 3.5).

For (2), a capacity sweep on one worker ran in five blocks, and each capacity is their median. On reads, cross-site request forgery (CSRF) validation and JWT verification together cost one step of the $\sqrt{2}$ rate grid in every block. On writes, the LightGBM scorer cost one step in the median and the Isolation Forest cost six, from 1,131 to 141 r/s, and one more step fell at the security headers in the median (at the audit chain in one block; Section 3.6). Three blocks with four and eight workers suggest that write capacity grew least from the audit chain upwards, but a read-mix negative control failed in all three, so that reading stays a hypothesis (Section 3.7).

For (3), five detectors were compared on the synthetic stream (Section 3.8). With only three injected test events their intervals overlap, and the synthetic data do not rank them. On real data, with models fitted on one list of announced pump-and-dump events and tested on 318 events from another, the intervals of the area under the precision-recall curve (PR-AUC) separate three groups (Table 16). On the synthetic alerts, LightGBM’s attributions beat random deletion orders and agreed with exact Shapley values on the top feature of every alert. For two of the three abuse patterns, though, an expected feature ranked second.

The method follows the benchmarking literature, which asks for repeated measurement summarised with confidence intervals (Georges et al., 2007; Kalibera & Jones, 2013; Papadopoulos et al., 2021) and shows that set-up details and noisy hosts can make a comparison unreliable (Curtsinger & Berger, 2013; Laaber et al., 2019; Mytkowicz et al., 2009). The chapter applies these practices to a ladder of security layers and adds two checks. Gates reject any run in which a layer could not be shown active when on and absent when off, and the repeat of L0, an A/A control, shows how far two runs of one configuration can differ.

## 2. Background

### 2.1. Machine-Learning Market-Abuse Detection and the Duty to Explain

Fraud and market-abuse detection has a supervised track (Lokanan & Sharma, 2022; Yi et al., 2023) and an unsupervised one, both mapped by a review of 104 studies (Hernandez Aros et al., 2024). Besides Isolation Forest (Liu et al., 2008), the Local Outlier Factor (LOF) and the One-Class Support Vector Machine (OCSVM) need no labels (Breunig et al., 2000; Schölkopf et al., 2001). In a thesis on capital-market fraud, Dinarvand (2020) found Isolation Forest robust on public anomaly-detection benchmark datasets, with a mean area under the receiver operating characteristic curve of 0.95 on them. The ADBench anomaly-detection benchmark, however, found no unsupervised detector statistically better than the others (Han et al., 2022).

Market-abuse detection works on different data from payment fraud, and confirmed manipulation events are few. Five studies work on cryptocurrency pump-and-dump schemes. Such schemes have been detected in exchange trade data (Kamps & Kleinberg, 2018; La Morgia et al., 2020), the second study treating pumps as anomalies. La Morgia et al. (2023) use verified events announced on Telegram and Discord to detect a pump within 25 seconds of its start. Xu and Livshits (2019) predict which coin will be pumped from 412 pumps organised in Telegram channels. Clough and Edwards (2023) enlarge the event list with announcements extracted automatically from Telegram channels, and this chapter’s real-data evaluation fits its models on that larger list and tests them on events from the verified list of La Morgia et al. (2023) (Table 16). On stock markets, manipulation has been treated as contextual anomalies in time series (Golmohammadi & Zaiane, 2015), and two reviews map the detection methods (Golmohammadi & Zaiane, 2012; Khodabandehlou & Hashemi Golpayegani, 2022). Spoofing, placing orders meant to be cancelled before they execute, leaves its trace in order-book data more than in a price series. The authors know of no public dataset with real spoofing labels. Tao et al. (2022) calibrate a model of an optimal spoofer to Level 2 order-book data from TMX and monitor the order book with a Wasserstein distance.

Article 22(1) of the General Data Protection Regulation restricts decisions ‘based solely on automated processing’ (European Parliament and Council of the European Union, 2016), so on its face an alert that an analyst reviews before anyone acts falls outside it. The Consumer Duty of the UK Financial Conduct Authority concerns outcomes for retail customers (Financial Conduct Authority, 2022a, 2022b). Surveillance itself falls under Article 16 of the EU Market Abuse Regulation (European Parliament and Council of the European Union, 2014). Guidance from the Information Commissioner’s Office and The Alan Turing Institute lists attributions such as SHAP (Shapley additive explanations) (Lundberg & Lee, 2017) among ‘supplementary’ strategies (Information Commissioner’s Office & The Alan Turing Institute, 2020). The AI Risk Management Framework of the US National Institute of Standards and Technology (NIST) asks for validity and explainability to be tracked with metrics (Tabassi, 2023). How far any of these duties reaches a surveillance alert is a legal question the chapter leaves open.

## 2.2. Measured Cost of Individual Security Controls

TLS 1.3 completes a full handshake in one round trip (Rescorla, 2018); optimising X25519 and Ed25519 raises server handshakes per second by 25% to 35% (Zhang et al., 2024). Following the post-quantum TLS benchmarks of Paquin et al. (2020), Kampanakis and Childs-Klein (2024) measured TLS 1.3 with hybrid P-256+ML-KEM-768 key exchange and certificate chains sized like those of the Module-Lattice-Based Digital Signature Algorithm (ML-DSA), against a classical P-256 baseline. Time to last byte (TTLB, from request to the last byte of the response) rose by under 5% on fast links. On slow links, a 32% increase in handshake time shrank to under 15% of TTLB for transfers of 50 KiB or more. A preprint that has not been peer reviewed finds that time to first byte almost doubles under mutual TLS (Anastasova & Kampanakis, 2025). These are per-connection costs, so the chapter measures a new-connection workload.

Carvalho et al. (2025) benchmarked transparent data encryption with TPC-H reads; at scale factor 1, AES-256 slowed MySQL by 4.2% (Community) to 21.5% (Enterprise). No other study in Table 1 covers pg_tde, which encrypts tables, indexes and the write-ahead log (WAL) (Percona, 2026b), and the authors’ search found no peer-reviewed benchmark of it. Service-mesh sidecar proxies add up to 269% latency and 163% more virtual CPU cores (Zhu et al., 2023).

## 2.3. Overheads of Privacy-Preserving Machine Learning

Privacy-preserving ML protects data during computation at far higher cost. Fully homomorphic inference on tree ensembles runs 477 to 40,969 times slower than plaintext (Frery et al., 2024). Early homomorphic neural-network inference took 250 s per batched prediction (Gilad-Bachrach et al., 2016), which hybrid two-party protocols cut by three orders of magnitude (Juvekar et al., 2018). Differential privacy cost about 1.3 accuracy points on MNIST and 7 on CIFAR-10 (Abadi et al., 2016). Secure aggregation for federated fraud detection grows quadratically with the number of clients (Byrd & Polychroniadou, 2020). None of these studies times such protections together on a real-time scoring path.

### 2.4. Real-Time Scoring and Tail Latency

TitAnt allows ‘tens of milliseconds at most for online detection including computation and communication costs’ (Cao et al., 2019). Railgun targets under 250 ms at the 99.9th percentile (Gomes et al., 2021). In eBay’s offline fraud benchmark, a LightGBM baseline of more than 10,000 trees recorded a p99 of 71.4 ms (Lu et al., 2022, Table 6). Clipper names 10 to 20 ms at p99 for interactive applications (Crankshaw et al., 2017), and Clockwork a 40 ms 99th percentile as an example (Gujarati et al., 2020, Section 2). In FTSE 100 stocks, latency-arbitrage races are decided within millionths of a second (Aquilina et al., 2022). Such budgets govern order entry at the venue. The chapter’s objectives are those of a scoring service instead: a p99 of 50 ms, within TitAnt’s budget, and one of 20 ms, matching Clipper. The chapter measures server time on one host, without the network costs TitAnt includes.

### 2.5. Post-Quantum Cryptography and Crypto-Agility

*Crypto-agility* means changing an algorithm or its parameters at one configuration point. In 2024 NIST standardised the post-quantum ML-KEM (Module-Lattice-Based Key-Encapsulation Mechanism) for key establishment (National Institute of Standards and Technology, 2024b), and ML-DSA and SLH-DSA (Stateless Hash-Based Digital Signature Algorithm) for signatures (National Institute of Standards and Technology, 2024a, 2024c). Symmetric primitives keep *Grover-bounded* security: Grover’s search reduces brute force to about its square root (Grover, 1996), so AES-256 keeps about 128 bits, and Argon2id has no public-key part (Biryukov et al., 2016, 2021). OpenSSL 3.5 (April 2025) ships the hybrid X25519MLKEM768 (OpenSSL Project, 2025); the results of Kampanakis and Childs-Klein (2024) suggest its cost is small on fast links. Their percentages, though, are of time to last byte over emulated links; this chapter’s handshakes cross the loopback interface, where processor time dominates. The benchmark’s proxy configures only classical groups, so the measured TLS layer is classical (Section 3.2).

### 2.6. Positioning of This Chapter

In October 2026 the authors searched arXiv, Crossref, Semantic Scholar, Google Scholar and the open web, pairing the name of each control with latency, overhead or benchmark. Scopus, Web of Science, IEEE Xplore and the ACM Digital Library were not searched directly. The detection studies of Section 2.1 were checked for serving latency and security cost in their abstracts only, and none reports either there. The search turned up no peer-reviewed latency measurement of JWT verification, CSRF validation, security headers or token revocation, and no study of the combined request-path cost of such layers around a latency-sensitive ML component.

None of the other studies in Table 1 has an ML component, so the table shows differences of method more than a gap in coverage. Two benchmarks closer in scope are not peer-reviewed: IronTrack (bizoxe, 2026) and a preprint that benchmarks FastAPI against the Triton inference server, without timing the authentication, de-identification or audit layers it describes (Ali, 2026).

**Table 1:** This chapter’s benchmark beside published measurements of security-control overhead. A dash marks a detail not compared.

| | This chapter | Naylor et al. (2014) | Carvalho et al. (2025) | Vidaković et al. (2024) | Zhu et al. (2023) | Kampanakis and Childs-Klein (2024) | IronTrack (bizoxe, 2026) |
| --- | --- | --- | --- | --- | --- | --- | --- |
| Control measured | TLS, pg_tde, inline ML scorer, audit chain, headers, CSRF, JWT, revocation, added one at a time | HTTPS against HTTP (before TLS 1.3) | AES TDE against no encryption | Application-level AES-256-GCM column encryption against plaintext | Service-mesh sidecar proxy against no mesh | Hybrid post-quantum key exchange and larger certificate chains against classical TLS 1.3 | HTTPS proxy against direct HTTP (proxy and TLS change together); JWT algorithms |

| | This chapter | Naylor et al. (2014) | Carvalho et al. (2025) | Vidaković et al. (2024) | Zhu et al. (2023) | Kampanakis and Childs-Klein (2024) | IronTrack (bizoxe, 2026) |
|---|---|---|---|---|---|---|---|
| System and workload | Python service, PostgreSQL; reads, scored orders, new connections | Popular public websites loaded in a headless browser | Oracle, MySQL, SQL Server; TPC-H analytic read queries | Node.js API on MariaDB; single-row reads and inserts | Two microservice benchmark applications on Kubernetes | s2n-tls; transfers of increasing size | Python API with PostgreSQL and a cache |
| Host | One shared bare-metal server; bench on pinned cores, interactive sessions on the operating-system cores | One client PC on 3G and fibre; third-party servers | – | One server, database on the same host | Several CloudLab servers | One cloud virtual machine; client and server in namespaces, emulated links | One desktop machine; load generator on the same host |
| Load model | Open loop: 25 reads and 5 orders per second; sweep from 25 to 6,400 requests per second on one worker, and on four and eight for five configurations, L3-GBDT on writes only | One client, sequential page loads, cache cleared | – | k6: sequential requests, then fixed request rates | Rates near each machine’s maximum | One client, serial connections | wrk, closed loop, fixed connection count |
| Statistic | Paired per-step differences of means over 22 blocks, 95% intervals, equivalence test; capacity at p99 ≤ 50 ms | Mean and median load time per site; no intervals | Elapsed time and resource use | Mean and percentiles; no intervals | Client latency and CPU; error bars are standard deviations | Median and upper percentiles of time to last byte; no intervals | Throughput and latency percentiles, mostly single runs |
| ML component | Yes, scored inside the order request | No | No | No | No | No | No |

## 3. Main Focus of the Chapter

### 3.1. Issues: Threat Model and Security Requirements

The system is analysed with STRIDE (Kohnfelder & Garg, 1999; Shostack, 2014). Figure 1 and Table 2 give each threat’s attack surface, mitigation and switching configuration.

The adversary (Lodderstedt et al., 2013; OWASP Foundation, 2025; Shostack, 2014; Temoshok et al., 2025) can (i) guess credentials automatically; (ii) intercept cleartext in transit; (iii) read the database files offline after a host compromise or disk removal; (iv) insert, modify or delete records in unprotected tables; and (v) escalate privilege by forging role claims or replaying session tokens. Excluded are cold-boot attacks and memory dumps, compromise of the token-signing secret or the encryption key provider, a database superuser on the host, supply-chain compromise of cryptographic libraries, and quantum adversaries. Database encryption mitigates (iii) only when the key provider is off the host; in the benchmark the file keyring sits beside the data directory, so only the cipher’s cost is measured.

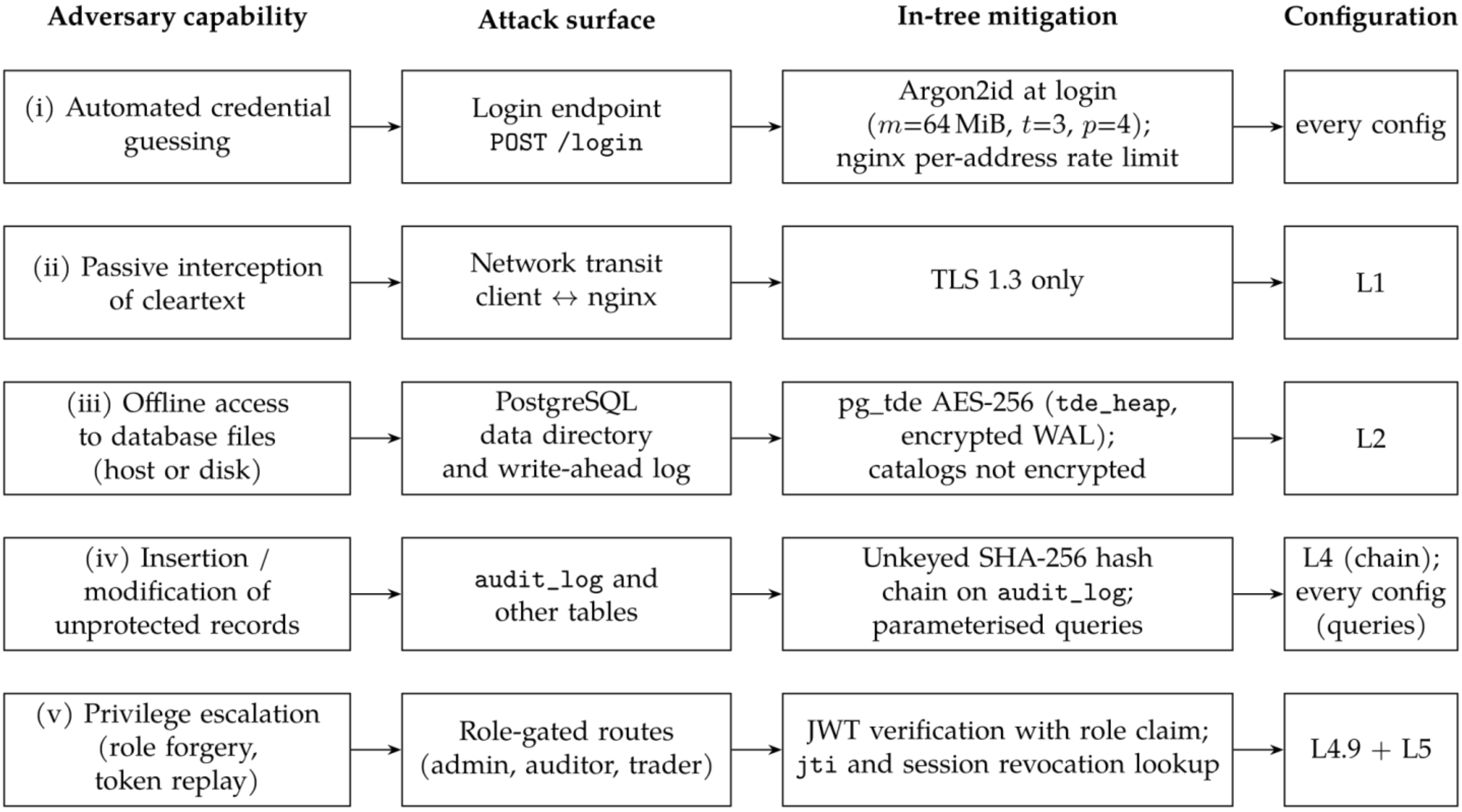

**Figure 1.** Adversary capabilities (i)–(v) mapped to attack surfaces, mitigations and the configuration that switches each on (Table 3). “Every config” marks mitigations present in all eleven configurations, whose cost no step isolates.

**Table 2:** STRIDE threats, the mitigation in the code, and the configuration that switches it on (“All”: present from L0).

| STRIDE category | Attack surface | Mitigation | Config. |
| --- | --- | --- | --- |
| Spoofing | Login endpoint | Argon2id password hashing, at login and registration only | All |
| | Login endpoint | nginx per-address rate limit (HTTP 429; see text) | All |
| | Session cookie | JWT signature, expiry and required claims verified on every authenticated request; below L4.9 the benchmark reads the user identifier from the unverified cookie | L4.9 |
| | Browser session | CSRF double-submit token on every state-changing request | L4.8 |
| Tampering | Database files at rest | Audit table: unkeyed SHA-256 hash chain, which detects an edit only against a trusted copy of the chain head. Other tables: PostgreSQL data checksums (accidental corruption only); `pg_tde` gives no page integrity | L4 (audit table) |
| | Audit-log records | Hash chain appended under a transaction-scoped lock; triggers reject `UPDATE`, `DELETE` and `TRUNCATE` | L4 |
| | Query parameters | Parameterised queries; bounded, typed request bodies | All |
| | Rendered pages | CSP with a per-request nonce; framing and MIME-sniffing protection | L4.7 |
| Repudiation | Order placement | Hashed `order_submitted` audit entry in the order’s own transaction, with a numeric user identifier. Attribution against other traders only | L4 (actor verified from L4.9) |
| Information disclosure | Network transit | TLS 1.3 only | L1 |
| | Browser to site | HSTS header from nginx (sent at L0 too, where plain HTTP makes browsers ignore it) | L1 |
| | Database files at rest | `pg_tde` AES-256 encryption of tables, indexes, TOAST and WAL; catalogues stay plaintext; protects only if the key provider is off the host | L2 |

| STRIDE category | Attack surface | Mitigation | Config. |
| --- | --- | --- | --- |
| | Application configuration | Secrets read from files; generic error responses | All |
| Denial of service | Public endpoints | nginx rate limit (see text); bounded request bodies | All |
| Elevation of privilege | Role-gated routes | Role-based access control on the verified JWT role claim | L4.9 |
| | Role-gated routes | Revocation lookup: revoked `jti`, ended session, inactive user or changed role | L5 |

*Note.* Argon2id: memory-hard password hash (RFC 9106). JWT: a signed token carrying identity and role; `jti`: its unique identifier, used to revoke one token. CSRF: a forged request from a logged-in browser. CSP: Content Security Policy. HSTS: HTTP Strict Transport Security. TOAST: PostgreSQL’s out-of-line storage for large values.

The audit chain’s protection in Table 2 is partial: an attacker with write access can rewrite every entry after an edit, or delete the newest entries, unnoticed. The rate limit is present in every configuration, set at 10,000 requests per second with a burst of 2,000 per address (Listing A1). That lies above every offered rate, so the measurements include only its checking cost, and at that setting it stops neither credential guessing nor denial of service. No production rate limit was set for v2; the prototype used 10 requests per second with a burst of 20 (Section 3.9).

The analysis gives six security requirements: SR-1 confidentiality in transit, SR-2 confidentiality at rest, SR-3 attribution of trader actions, SR-4 role-gated access with revocation effective at the next request, SR-5 a cryptographic surface that names, for each algorithm, where a post-quantum migration must change it, and SR-6 availability under abusive volume. Because the server signs tokens with a secret it holds and can rewrite the unkeyed chain, SR-3 holds against other traders only and falls short of non-repudiation in the cryptographic sense. Post-quantum token signatures would need code changes and new token storage, which SR-5 accepts. The benchmark measures the cost of SR-1 to SR-4; SR-5 is a design property that was not tested. At the benchmark’s rate-limit setting SR-6 is not met (Section 3.1).

## 3.2. System Design

### 3.2.1. Deployment Topology

An nginx reverse proxy terminates TLS and forwards plain HTTP over the loopback interface to one FastAPI service on the uvicorn server (Figure 2), which reaches PostgreSQL 18 over a Unix-domain socket.

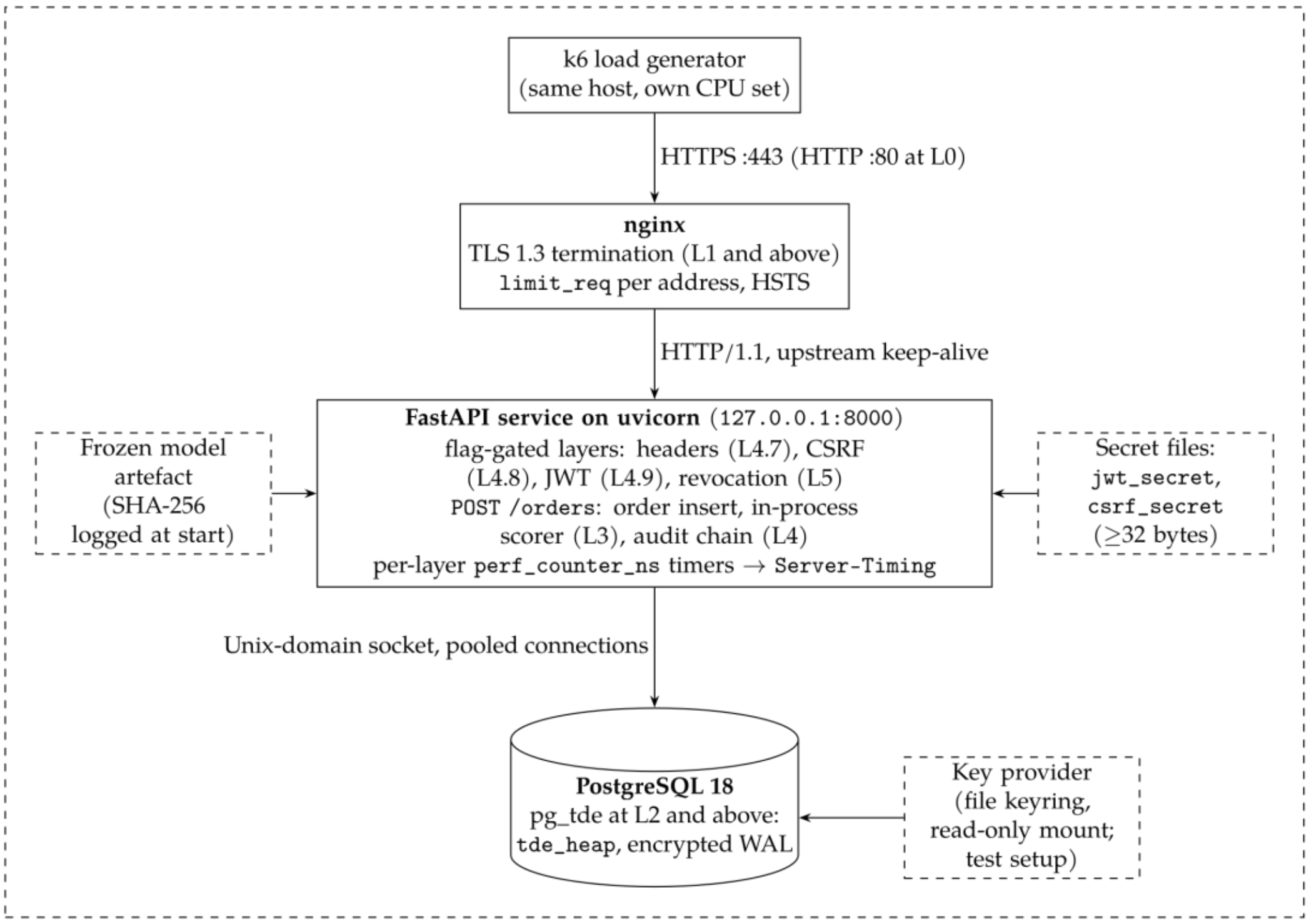

**Figure 2.** Measured deployment on one shared host. nginx terminates TLS from L1; the scorer runs in-process. Dashed boxes are read-only mounts.

TLS is switched by the nginx configuration, database encryption by the encrypted data directory together with the server setting `pg_tde.wal_encrypt` (Listing A2), and scoring by the scorer flag `SCORE_MODE`. The model loads at start in every configuration, so L3 adds only the scoring call. Per-layer timers report each layer’s duration in a `Server-Timing` header, but headline latencies come from k6.

### 3.2.2. Detection Pipeline

At L3 the order handler fetches the symbol’s recent price and volume points, computes five features and scores them inside the order’s transaction (Figure 3). The score is returned in the HTTP 202 response and never stored. The latency measured for an order covers its scoring; the time from an order to a stored or reviewed alert lies outside it. The service never writes alerts: the `anomalies` table read by the benchmark holds ten seeded placeholder rows with random scores and contributions. Perturbation explanations exist only offline. One extractor, shared by training, evaluation and serving, computes the features over one 30-point window:

**`price_volatility`:** population standard deviation of prices over their mean;

**`volume_change_rate`:** $(v_{last} - v_{first})/v_{first}$;

**`price_momentum`:** $(p_{last} - \bar{p})/\bar{p}$;

**`bid_ask_spread`:** $(p_{max} - p_{min})/\bar{p}$, a high–low price range despite its name (the synthetic data carry no quotes), called *range* below;

**`time_of_day`:** $(60h + m)/1440$ of the last point; zero on every row of the daily synthetic data.

One rule sets every threshold: flag the validation fold’s top $k$ scores, $k$ being training prevalence times fold size, and freeze the threshold with the model. Both scorers are trained on synthetic data; an offline evaluation also fits both model types afresh to real pump-and-dump windows, without `time_of_day` (Section 3.8). A start-up self-check rescores 20 stored reference vectors and refuses any difference.

Nothing about the order itself (size, price or trader) enters the features, and the service never writes price points, so within a run every order on a symbol receives the same score. Scoring sits inside `POST /orders` to put a model call of realistic cost on the measured request path. That is a device of the benchmark; a surveillance design would also score the order and the trader’s activity.

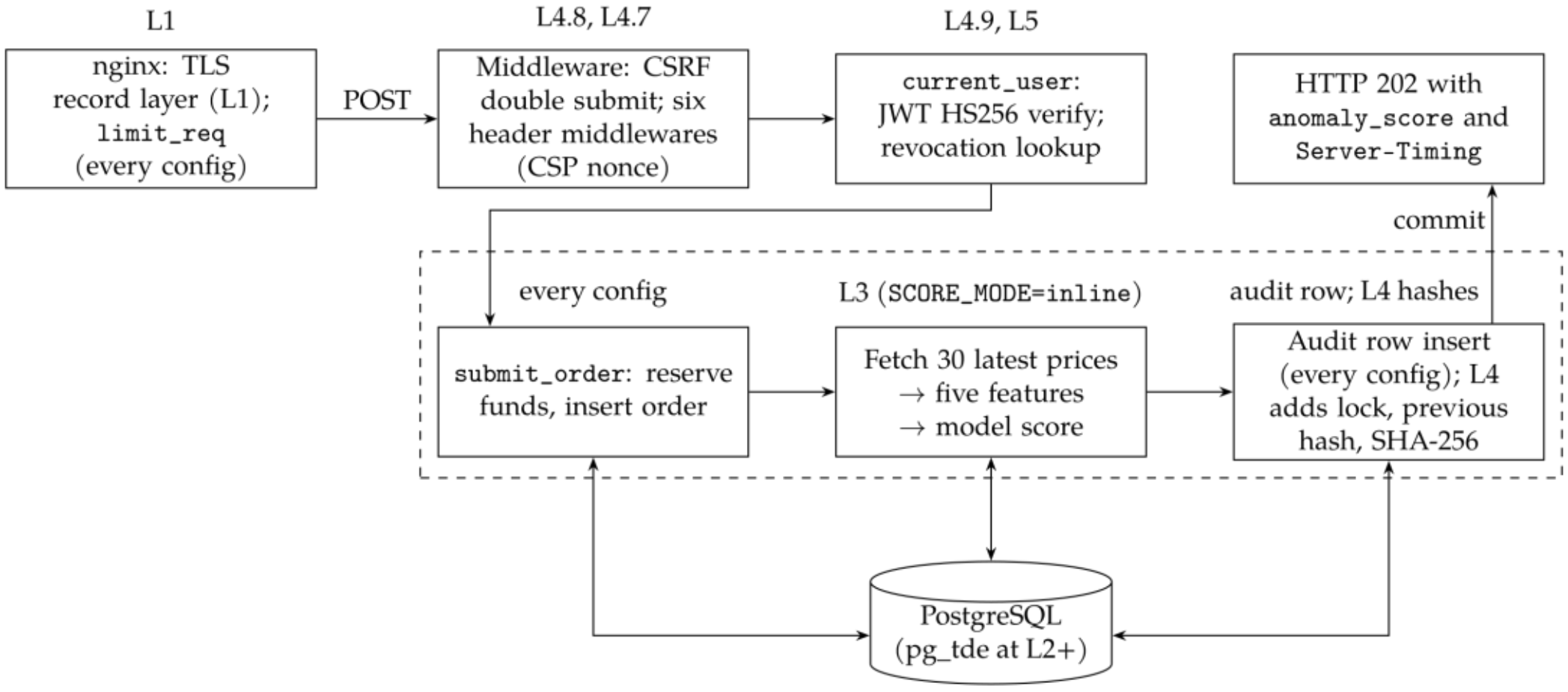

**Figure 3.** Request path of `POST /orders` and the configuration behind each step. The dashed box is one READ COMMITTED transaction.

### 3.2.3. Layered Configurations

Table 3 lists the eleven configurations. L0b repeats L0 unchanged, so any L0–L0b difference is noise or drift. Above the scorer, L4 to L5 are built on L3-GBDT, and in T1 on L3-IF (Section 3.4). The nginx configurations differ only in TLS lines.

**Table 3:** Layered configurations. L3-IF branches off L2. The last column names the workload that exercises the mechanism: read mix, write mix or new connections.

| Config | Adds | Switch | On the measured request path? |
| --- | --- | --- | --- |
| L0 | Bare service: plain nginx, every layer flag off; per-layer timers on, as in every rung | none | Every request |
| L0b | Nothing (A/A control) | none | Every request |
| L1 | TLS 1.3 at nginx | nginx TLS configuration | Every request; handshake on new connections only |
| L2 | `pg_tde` AES-256: encrypted heap, indexes and WAL | encrypted data directory; `pg_tde.wal_encrypt` | Writes (WAL encryption at commit); reads only on a buffer-cache miss (in T1, about 0.013 blocks per request from outside shared buffers, database-wide, including background reads) |
| L3-GBDT | Inline LightGBM score of the symbol’s window | `SCORE_MODE=inline` | Writes only |
| L3-IF | Inline Isolation Forest score (branch off L2) | `SCORE_MODE=inline`, Isolation Forest artefact | Writes only |
| L4 | Lock, previous hash and SHA-256 on the `order_submitted` audit row | `ENABLE_AUDIT_HASHING` | Writes only |
| L4.7 | Six security-header middlewares, per-request CSP nonce | `ENABLE_SECURITY_HEADERS` | Every response the application completes (a CSRF 403 and nginx’s own 429 or 502 carry none) |
| L4.8 | CSRF double-submit middleware | `ENABLE_CSRF` | Every request; token validated on writes only |
| L4.9 | JWT HS256 verification | `ENABLE_AUTH` | Every authenticated request |
| L5 | `jti` revocation lookup (full system) | `ENABLE_JTI_REVOCATION` | Every authenticated request |

#### 3.2.4. Crypto-Agile Design

Table 4 lists the cryptographic parameters with the NIST post-quantum replacements (National Institute of Standards and Technology, 2024a, 2024b, 2024c). No post-quantum primitive is measured.

**Table 4:** Crypto-agile design and post-quantum migration status. *Unchanged*: the primitive keeps adequate strength against a quantum attacker. *Parameters only*: the primitive stays and its parameters are reviewed. *Migrate*: the primitive must be replaced. FIPS: NIST Federal Information Processing Standard. HMAC: keyed hash. ECDHE, ECDSA: elliptic-curve key exchange and signature.

| Axis | Current primitive | PQC target | Status | Files a swap touches |
| --- | --- | --- | --- | --- |
| Password hashing | Argon2id | Argon2id | Parameters only (memory-hard; Grover-bounded) | `app/layers/auth.py` |
| Database encryption | `pg_tde` AES-256 (CBC pages, CTR WAL, AES-GCM key wrapping) | Same | Unchanged; AES-256 set explicitly (default AES-128) (Percona, 2026a, 2026c) | `postgresql.conf`, `build_golden_pg.sh`; new keys only |
| Audit chain | SHA-256 | SHA-256 | Unchanged | `app/storage/audit.py` |
| Token signing | HMAC-SHA256 (JWT HS256); random secret file of ≥32 bytes, length enforced, randomness not | HS256 while the issuer verifies; ML-DSA (FIPS 204) if verifiers must not hold the secret | Unchanged as deployed; migrate only with that change, which needs new token storage | `app/layers/auth.py`, `app/main.py`, `app/deps.py`, `app/routers/auth.py` |
| CSRF token | HMAC-SHA1 (library default) | HMAC-SHA256 | Parameters only (replace SHA-1) | `app/layers/csrf.py` |
| TLS record cipher | AES-128-GCM as negotiated (AES-256-GCM and ChaCha20-Poly1305 also offered) | AES-256-GCM | Parameters only (server preference to AES-256-GCM) | nginx TLS configuration |
| TLS key exchange | ECDHE over X25519 (secp384r1 offered) | Hybrid X25519MLKEM768 (ML-KEM, FIPS 203) | Migrate. Supported since OpenSSL 3.5 (OpenSSL Project, 2025); needs NGINX built against OpenSSL ≥ 3.5 (*Post-Quantum Cryptography (PQC) Support in NGINX*, 2025), which the measured image is; blocked by `ssl_ecdh_curve X25519:secp384r1` | nginx TLS configuration (one line; Listing A1) |
| Session-cookie transport | HttpOnly, Secure, SameSite=Strict cookie over TLS | Inherits TLS key exchange | Migrate with the row above | none of its own |
| TLS server certificate | ECDSA P-256 | ML-DSA (FIPS 204) | Migrate; outside this plan | certificate generation in the benchmark runner |
| Service-to-service | nginx to the service: plaintext HTTP over loopback TCP; service to PostgreSQL: Unix socket | ML-KEM if a network hop appears | Unchanged | none |

The hard case in Table 4 is token signing. As deployed it stays, since HS256 is a keyed hash and the cookie carrying it migrates with TLS key exchange. But if verifiers must not hold the secret, token signing must migrate, and signature size becomes a problem. An ML-DSA-65 signature is 3,309 bytes (National Institute of Standards and Technology, 2024a), or 4,412 base64url characters, more than the 4,096 bytes per cookie that browsers should support (Barth, 2011). Even ML-DSA-44’s 2,420 bytes leave little room. Key exchange should migrate first, since traffic recorded today could be decrypted once a cryptographically relevant quantum computer exists.

The explanation page is meant to carry per-alert explanations, the kind of information that GDPR Arts 13–15 describe (European Parliament and Council of the European Union, 2016). In the benchmark it serves the seeded placeholder rows, and whether those duties reach an alert that an analyst reviews is left open (Section 2.1).

### 3.3. Implementation

With session tickets off, every new connection makes a full TLS handshake. The middleware is pure ASGI (Python’s asynchronous server interface), so its per-layer costs hold for that implementation only.

Catalogues are not encrypted: ANALYZE copied sampled e-mail values into `pg_statistic` in plaintext, so both builds set `STATISTICS 0` on the e-mail and password-hash columns. Other columns are still sampled (Section 3.10.2).

The audit append first takes a transaction-scoped advisory lock and refuses to run outside an explicit READ COMMITTED transaction. With hashing off the row is still written, with empty hash fields and no lock. L4 therefore adds the isolation check, the lock, the read of the previous hash, the hash and its timing span, plus two 64-character hexadecimal digests that enlarge the row, its WAL record and its index work.

The L5 lookup is a single query on the request’s own pooled connection and refuses a revoked `jti`, a missing session, an inactive user or a changed role. Without it, at L4.9, a logged-out token stays valid until it expires.

CSRF uses the double-submit pattern: every state-changing request must echo a cookie’s random token in a header that another site cannot read. Secrets come from files (the JWT secret always, the CSRF secret from L4.8), and the service refuses to start if either is shorter than 32 bytes or the two are equal. Two shortcuts remain. The service connects to PostgreSQL as superuser, so compromising it gives an attacker the superuser capability that the threat model excludes. It also logs its model’s SHA-256 digest without refusing a different file; only the benchmark’s gate compares that digest with the expected one (Section 3.4).

### 3.4. Benchmark Method and Dataset

The v2 benchmark removes the faults of the earlier one (Section 3.10.1). It keeps raw sub-microsecond timings and computes exact quantiles, where the earlier one rounded percentiles to the millisecond.

**Host.** One server, an AMD EPYC 9224 (24 cores, 48 hardware threads) with 251 GB of memory, ran Ubuntu 24.04 and native Docker without a hypervisor. The runner enforced and recorded the *performance* frequency governor; processor idle states (C-states) were left as the host had them and not recorded. The containers used host networking and whole cores with their hardware-thread siblings. PostgreSQL had cores 6 to 9, nginx 10 and 11, the application 12 to 17 and k6 18 to 23. Interactive sessions, including other users’, were confined to cores 0 to 5. Daemons and other users’ containers could run on any core, the benchmark’s included. The host was shared: between 5 and 8 user sessions, including the operator’s, were logged in during T1 and between 7 and 15 during T2. Host-wide load was logged but not held constant. The one-minute load average before a config-run reached 5.0 in T1, 5.9 in T2 and 7.9 in T3.

**Workload.** k6 drove an open-loop *constant-arrival-rate* load (Grafana Labs, n.d.-a, n.d.-b; Schroeder et al., 2006). The *read mix* requests four `GET` pages through every layer except scoring and audit hashing. The *write mix* posts a JSON order that never matches, is scored synchronously (L3), appends a hashed audit entry (L4) and is the only request whose CSRF token is compared (L4.8). Orders are spread over 16 trader accounts, except below L4.9 in T1 and T0 (‘Design’). The *new-connection workload* disables connection reuse and session resumption. Logins precede the measured windows of T0 to T3, so Argon2id enters no number there; tiers T1L and T2L measure the login itself (‘Design’). Read and write windows ran one after the other, never together, so each capacity holds for one mix alone. For those mixes, at offered rate $r$, k6 preallocated $\max(30, \lceil r/4 \rceil)$ virtual users, up to

max(100, r), and dropped an iteration when none was free. nginx ran four worker processes, and each application worker pooled eight database connections. Outside T1b, every relation was prewarmed into 8 GB of shared buffers. The database’s size was not recorded; in T1 about 0.013 blocks per request came from outside those buffers (Table 3).

**Design.** T1, the low-load ladder, runs each configuration on one worker at 25 reads and 5 orders per second, and opens 600 new connections at 10 per second. Each mix gets a 30-second warm-up and a 150-second window. Its 22 blocks form a Williams design (Williams, 1949), which balances position and first-order carryover. Each of the 242 config-runs restarts the stack on a fresh, checksummed database copy. A pre-pilot rule would have added blocks had $\sqrt{2}\,\sigma$ of the pooled negative controls in blocks 1 to 3 exceeded 0.42 ms; the pilot gave $\sigma = 0.047$ ms, almost wholly from read cells (Section 3.10.3).

T1 built L4 to L5 on the Isolation Forest (Section 3.5). Orders were also booked differently. In T1, as in T0, L0 to L4.8 booked every order on one trader row while L4.9 and L5 spread orders over 16. The write step L4.8 to L4.9 therefore changed JWT verification and booking at once. At five orders per second the row is judged uncontended, though that was not measured. For both reasons T1 results are never pooled with T2’s.

T0, the timer-cost tier, runs the bare configuration with timers on and off (10 Williams blocks at T1’s read and write rates).

T1b, the forced-decrypt tier, asks what T1’s cache hid, since pg_tde decrypts a page only when it is read from storage. It runs the read mix alone on L0, L0b, L1 and L2, on one worker at 25 requests per second for 150 seconds, with a 30-second warm-up. Shared buffers shrink to 32 MB with no prewarm, and the database is inflated by 525,600 one-minute bars for each of 22 symbols. A quarter of the read requests, the `/stocks/{symbol}?before=` reads, go to cold history, and the other three endpoints stay in the mix. A `miss_ratio` gate fails a config-run with fewer than 0.5 database pages per read request from outside shared buffers. T1b’s 12 blocks form a Williams design, and its three steps (L0 to L0b, L0 to L1, L1 to L2) form one Holm family.

T1L and T2L share a workload. Each iteration fetches the login form, which is left out of the numbers, and posts one login with a fresh cookie jar. No session is reused, so every login runs one Argon2id verification. T1L runs L0, L1, L4.8 and L5 on one worker at 5 logins per second in 12 Williams blocks, with its three steps as one Holm family. T2L, a single block in random order, runs L0 and L5 from 1 to 64 logins per second in doubling steps, against a 99th-percentile objective of 500 ms. Both use a 10-second warm-up and 60-second windows.

T2, the capacity sweep, runs every configuration on one worker at 17 offered rates from 25 to 6,400 r/s in $\sqrt{2}$ steps, with a 20-second warm-up and 60-second windows. The cells of a block run in random order. Once the two next-lower rates have breached for every mix, a rate is skipped and counted as a breach. Five blocks ran (935 config-runs).

T3 repeats the sweep on four and eight application workers for L0, L2, L4 and L5, and for L3-GBDT on writes only. Only the worker count changed; the application kept its 12 logical CPUs. Three blocks of 170 config-runs ran (510), each with the cells in random order, and every capacity is reported as in T2: the median over blocks, with each block’s value where they differ.

**Validation gates.** Gates check that each layer is active exactly where configured, and one failed config-run stops the campaign. Each gate looks for a sign that must be present from its rung up and absent below it: a full TLS handshake on every new connection from L1, a `score` span on every sampled order from L3, a hashed and verifiable audit row for each order from L4 (in the sweep, at least one per accepted order), CSRF rejection (HTTP 403) of an order without its token from L4.8, and revocation queries only at L5. From L2, a seeded canary string must be absent from the relation files and the write-ahead log on disk; below L2 it is found. The search covers the `base`, `global` and `pg_wal` directories, but not other data-directory files such as transaction status and server logs. A further gate checks each worker’s model digest (SHA-256).

**Data, code and artefacts.** Every price series, trader account and order used here is synthetic, so no personal data or human participants are involved and no ethics approval was required. A public repository, https://github.com/sakemyali/layered-security-bench-artifacts, holds the raw benchmark results, the analysis script, the k6 load scripts, the nginx and Docker Compose configurations and the synthetic data generator; the application code is withheld. The raw k6 samples and run logs, too large for the repository, are on Zenodo (https://doi.org/10.5281/zenodo.24046136). The latency and capacity figures can be recomputed from the raw results but not re-measured.

### 3.4.1. Statistical Analysis

The T1 outcome is the per-run mean latency of each mix. A layer’s effect is the difference between adjacent configurations within a block, reported as the mean over 22 blocks with a 95% bias-corrected and accelerated (BCa) bootstrap interval (Efron, 1987). A step is *resolved* when a paired *t*-test rejects zero (Holm-corrected over the primary family (Holm, 1979)), and *equivalent* when two one-sided tests (TOST) (Schuirmann, 1987) place its 90% paired-*t* interval inside ±0.5 ms. TOST *p*-values are left unadjusted; a Holm adjustment over the 17 TOST tests, computed as a check, changes no verdict.

The paired-*t* interval is primary and the BCa interval a check. Both intervals, the 17 primary tests, the margin and the capacity objectives were fixed before the pilot. Planning assumed 20 blocks, a paired SD of 0.42 ms and a two-sided $\alpha$ of 0.05/17 (Bonferroni over the primary family). The smallest effect detectable at 80% power was then about 0.4 ms (about 0.28 ms at $\alpha = 0.05$), so a 0.5 ms margin was expected to let every primary step end resolved or equivalent. That size suited the test’s power but is wide for this service. It is 38% of the bare read (1.31 ms) and 20% of the bare order (2.53 ms), so a step can pass while costing more than a third of a bare read. The whole read-path stack, at 0.347 ms, fits inside it. The results therefore also give each step’s verdict at a margin of 10% of bare latency, about 0.13 ms per read and 0.25 ms per order. Both margins apply to means; tails were not tested against them. Where the two intervals disagree on the skewed write mix, the verdict rests on the parametric one (Section 3.10.3). `Server-Timing` spans attribute the resolved steps, and an in-process microbenchmark of each primitive, run on the application’s cores, gives the floor under them (Table 7).

T2’s objective is a 99th percentile of at most 50 ms, with 20 ms as secondary (Section 2.4). The capacity rule, fixed before the sweep, takes per block and mix the highest offered rate held with no dropped iteration, failed request or worker restart, and with no breach or missing cell below it. A capacity $r$ therefore places the limit between $r$ and $\sqrt{2}\,\mathrm{r}$. A capacity cost is the median of the paired per-block changes.

## 3.5. Results: Layered Overhead at Low Load

Four of the 17 primary tests are resolved and 13 are equivalent within the 0.5 ms margin (Table 5 and Figure 4). Two of the resolved steps, JWT verification and revocation on reads, also pass TOST, so 15 of the 17 primary steps are equivalent within ±0.5 ms. All 242 T1 config-runs passed every gate and achieved the offered load (25.00 to 25.01 reads and 5.00 to 5.01 orders per second). Absolute latencies per configuration are in Table 6.

**Table 5:** Per-step latency differences at low load (T1, 22 blocks; T0, 10 blocks). Difference = mean latency of the later configuration minus the earlier one, paired within block, in ms per request (per new connection for the handshake row) and as a percentage of the bare L0 mean (1.31 ms per read, 2.53 ms per order), with a 95% BCa bootstrap interval over blocks. TOST at $\delta = 0.5$ ms on the 90% paired-*t* interval; Holm-adjusted *p* for the primary difference tests only (TOST *p* is unadjusted). In T1 the ladder above the scorer runs on the Isolation Forest (L3-IF), so LightGBM appears as secondary contrasts. The T0 rows are timers-off minus timers-on.

| Step | Workload | Diff. (ms) | % bare | 95% CI (ms) | TOST / Holm *p* | Verdict |
| --- | --- | --- | --- | --- | --- | --- |
| *Primary steps (Holm over 17 tests: 16 rows plus the handshake)* | | | | | | |
| L0→L1 | read | +0.03 | +2.2 | [−0.02, +0.08] | $2×10^{-14}$ / 1.000 | equivalent |
| L0→L1 | write | +0.12 | +4.7 | [−0.10, +0.55] | 0.012 / 1.000 | equivalent[‡] |
| L1→L2 | read | +0.04 | +2.8 | [−0.01, +0.09] | $8×10^{-15}$ / 1.000 | equivalent |
| L1→L2 | write | −0.04 | −1.6 | [−0.59, +0.15] | 0.004 / 1.000 | equivalent[‡] |

| Step | Workload | Diff. (ms) | % bare | 95% CI (ms) | TOST / Holm $p$ | Verdict |
|---|---|---|---|---|---|---|
| L2→L3-IF | read | −0.01 | −1.0 | [−0.07, +0.02] | $5×10^{-16}$ / 1.000 | equivalent |
| L2→L3-IF | write | +5.02 | +198.3 | [+4.76, +5.27] | 1.000 / $2×10^{-19}$ | resolved |
| L3-IF→L4 | read | −0.02 | −1.3 | [−0.06, +0.03] | $3×10^{-16}$ / 1.000 | equivalent |
| L3-IF→L4 | write | −0.05 | −2.1 | [−0.39, +0.30] | 0.010 / 1.000 | equivalent |
| L4→L4.7 | read | +0.04 | +3.2 | [+0.001, +0.08] | $3×10^{-16}$ / 0.709 | equivalent[§] |
| L4→L4.7 | write | −0.03 | −1.3 | [−0.27, +0.12] | $6×10^{-5}$ / 1.000 | equivalent |
| L4.7→L4.8 | read | +0.03 | +2.2 | [−0.01, +0.07] | $8×10^{-16}$ / 1.000 | equivalent |
| L4.7→L4.8 | write | +0.14 | +5.5 | [−0.02, +0.29] | $1×10^{-4}$ / 1.000 | equivalent |
| L4.8→L4.9 | read | +0.085 | +6.5 | [+0.04, +0.13] | $1×10^{-14}$ / 0.017 | resolved, within ±0.5 ms |
| L4.8→L4.9[†] | write | +0.004 | +0.2 | [−0.15, +0.15] | $2×10^{-6}$ / 1.000 | equivalent |
| L4.9→L5 | read | +0.155 | +11.8 | [+0.12, +0.20] | $9×10^{-14}$ / $4.5×10^{-6}$ | resolved, within ±0.5 ms |
| L4.9→L5 | write | +0.08 | +3.0 | [−0.05, +0.17] | $2×10^{-7}$ / 1.000 | equivalent |
| L0→L1 handshake | new conn. | +1.08 | – | [+0.96, +1.19] | 1.000 / $7×10^{-13}$ | resolved |
| *Secondary scorer contrasts (unadjusted)* | | | | | | |
| L2→L3-GBDT | read | −0.03 | −2.2 | [−0.07, +0.02] | $3×10^{-15}$ / – | equivalent |
| L2→L3-GBDT | write | +0.49 | +19.4 | [+0.30, +0.65] | 0.464 / – | resolved |
| L3-IF→L3-GBDT | read | −0.01 | −1.1 | [−0.06, +0.02] | $7×10^{-17}$ / – | equivalent |
| L3-IF→L3-GBDT | write | −4.52 | −178.8 | [−4.83, −4.27] | 1.000 / – | resolved |
| L0→L0-nt (T0 timers) | read | −0.01 | – | [−0.03, +0.01] | $3×10^{-12}$ / – | equivalent |
| L0→L0-nt (T0 timers) | write | −0.13 | – | [−0.31, −0.003] | $7×10^{-4}$ / – | equivalent[§] |

[†]Also changes order booking from one trader row to 16 traders (Section 3.4); not measured separately. [‡]Equivalent on the paired-$t$ interval, but the 95% BCa interval passes the margin. [§]The BCa interval excludes zero; the paired-$t$ test does not reject.

**Table 6:** Latency per configuration at low load (T1, 22 blocks, one worker), in ms: for each statistic of a 150-second run, the mean over blocks with its SD in brackets. Write values from L4 to L5 are on the Isolation Forest ladder, and at L4.9 and L5 they also include the change of order booking. At five orders per second the write p99 rests on the slowest few orders of a run, so its SD across blocks is large and exceeds the mean for L0b and L1.

| | Read mix | | | Write mix | | |
|---|---|---|---|---|---|---|
| **Configuration** | **Mean** | **p95** | **p99** | **Mean** | **p95** | **p99** |
| L0 | 1.31 (0.10) | 2.16 (0.48) | 2.23 (0.49) | 2.53 (0.36) | 2.88 (0.52) | 3.88 (3.78) |
| L0b | 1.32 (0.09) | 2.29 (0.41) | 2.36 (0.43) | 2.58 (0.34) | 3.04 (0.43) | 4.91 (5.50) |
| L1 | 1.34 (0.13) | 2.11 (0.50) | 2.21 (0.50) | 2.65 (0.69) | 4.33 (6.65) | 5.18 (9.66) |
| L2 | 1.37 (0.11) | 2.33 (0.42) | 2.39 (0.44) | 2.61 (0.33) | 3.10 (0.47) | 3.30 (0.49) |
| L3-IF | 1.36 (0.12) | 2.24 (0.46) | 2.31 (0.49) | 7.63 (0.73) | 8.49 (1.05) | 8.68 (1.10) |
| L3-GBDT | 1.35 (0.11) | 2.20 (0.48) | 2.26 (0.50) | 3.10 (0.46) | 3.64 (0.70) | 3.84 (0.72) |
| L4 | 1.34 (0.10) | 2.22 (0.46) | 2.39 (0.43) | 7.57 (0.50) | 8.84 (1.03) | 9.10 (1.05) |
| L4.7 | 1.39 (0.10) | 2.28 (0.46) | 2.40 (0.48) | 7.54 (0.29) | 8.84 (1.00) | 9.96 (4.15) |
| L4.8 | 1.42 (0.10) | 2.32 (0.47) | 2.45 (0.49) | 7.68 (0.36) | 9.12 (0.96) | 9.95 (3.15) |
| L4.9 | 1.50 (0.11) | 2.44 (0.47) | 2.60 (0.47) | 7.68 (0.25) | 9.06 (0.97) | 9.37 (0.94) |
| L5 | 1.65 (0.12) | 2.63 (0.56) | 2.71 (0.59) | 7.76 (0.24) | 9.07 (1.03) | 9.43 (1.02) |

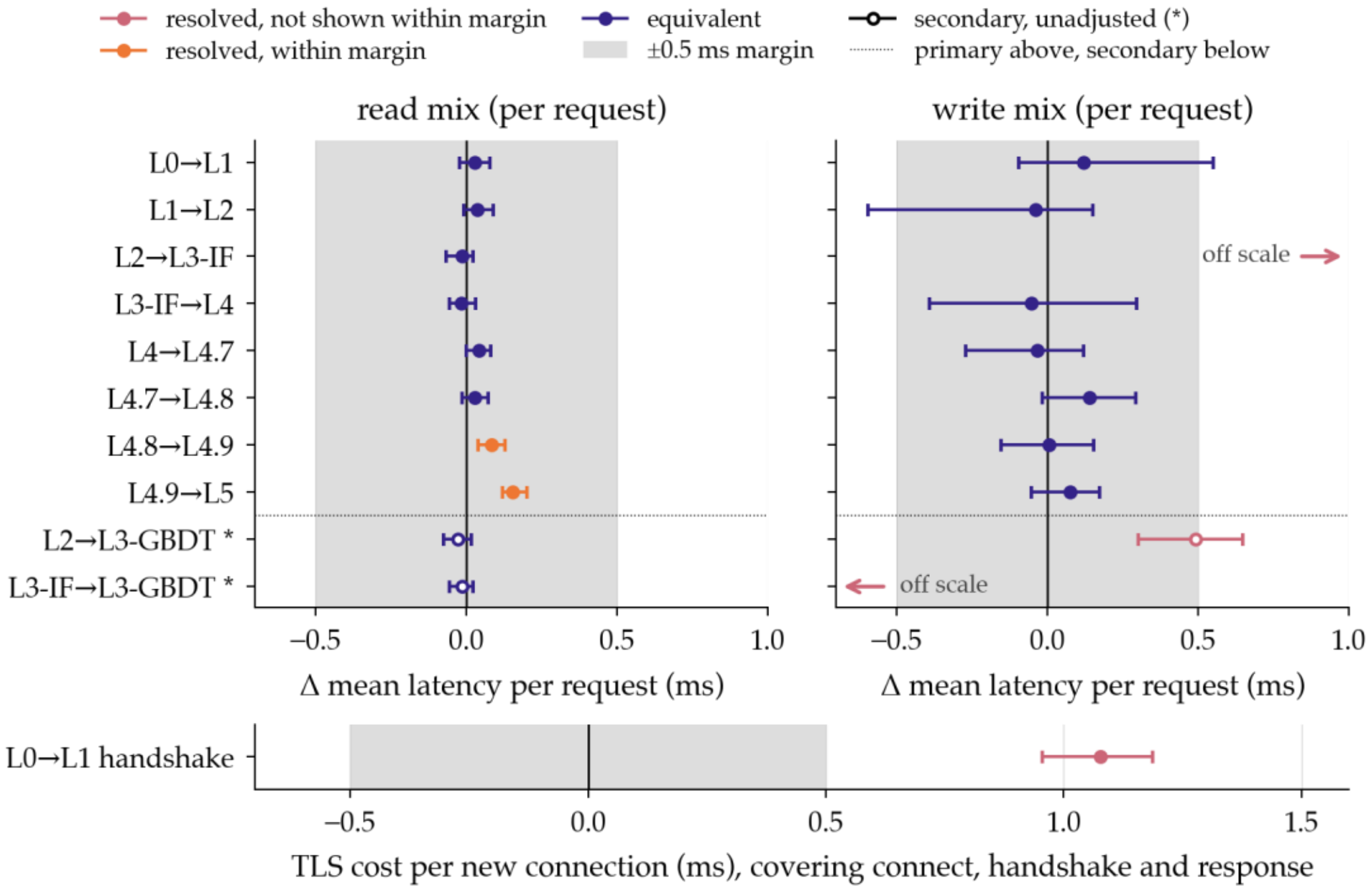

**Figure 4.** Per-step latency differences at low load (T1), in ms: mean paired difference with its 95% BCa interval over 22 blocks. Equivalence is judged on the 90% paired-*t* interval, so a BCa bar can cross the margin. The two off-scale write steps are L2 to L3-IF, 5.02 ms [4.76, 5.27], and L3-IF to L3-GBDT, −4.52 ms [−4.83, −4.27].

Scoring is the largest cost on the write path. The Isolation Forest scorer added 5.02 ms [4.76, 5.27] per order, 198% of the bare order (span 5.13 ms). The deployed LightGBM scorer added 0.49 ms (span 0.59 ms). That step is resolved, but its 90% interval, [0.34, 0.64], crosses 0.5 ms, so it is not shown to lie within the margin. Both the step and the `score` span include the query for the symbol’s price window, which was not timed apart from the model call. The Isolation Forest figure is that of scikit-learn’s single-row prediction path, which timed alone took 4.03 ms, 191 times the LightGBM score (Table 7). On reads, JWT verification added 0.085 ms [0.040, 0.129] (span 0.07 ms), and the revocation lookup added 0.155 ms [0.120, 0.201]. The revocation span (0.26 ms) exceeds its step because it absorbs a first-query cost (net 0.10 to 0.16 ms). Both costs hold at T1’s 25 reads per second and may not carry over to other rates. In T2 the same JWT, CSRF and revocation spans, timed on orders, were smaller at 400 r/s than at 25 r/s: 52 to 63% of their low-rate values, for a reason not identified. TLS 1.3 added 1.08 ms [0.96, 1.19] per new connection, whose median latency rose from 1.02 to 2.14 ms. Measured at the client over loopback, this cost covers the full handshake, the client’s certificate check and the response, without session resumption. It is a latency per handshake at 10 new connections per second; the server’s handshake throughput was not measured.

**Table 7:** Single-call cost of each security primitive, timed in process: one `perf_counter_ns` sample per call after a warm-up of one tenth of the calls, with the garbage collector off, inside the application image.[a] These are floors under the `Server-Timing` spans, not decompositions of them.

| Primitive | Unit | Median | p95 | Calls |
| --- | --- | --- | --- | --- |
| Argon2id hash | ms | 40.8 | 41.3 | 200 |
| Argon2id verify | ms | 39.3 | 40.1 | 200 |
| JWT issue | µs | 17.0 | 17.7 | 2,000 |
| JWT verify | µs | 13.2 | 13.6 | 2,000 |
| CSRF token match | µs | 23.7 | 24.7 | 2,000 |
| Audit entry hash | µs | 4.7 | 4.8 | 2,000 |
| Feature extraction | µs | 20.8 | 21.8 | 2,000 |
| LightGBM score, one row | µs | 21.1 | 24.9 | 2,000 |
| Isolation Forest score, one row | µs | 4,027.2 | 4,067.4 | 2,000 |
| Scorer call (features and LightGBM) | µs | 55.5 | 60.8 | 2,000 |

[a] AMD EPYC 9224 24-Core Processor, CPU set 12-17,36-41 (12 logical CPUs), 1 thread per call; Argon2id runs its own 4 lanes (t=3, m=64 MiB, p=4). Model artefacts by the first eight characters of their SHA-256: LightGBM `c49348c6`, Isolation Forest `03c57b13`, the files the campaigns served.

Every other step was equivalent on both mixes; the values below keep the third decimal that Table 5 rounds away. For TLS on kept-alive connections and for pg_tde with a warm cache (Section 3.10.2; cold reads are in Table 8), the write verdict rests on the paired-*t* interval alone, because the BCa intervals cross the margin (note ‡): per order TLS cost 0.119 ms [−0.096, 0.549] and pg_tde cost −0.039 ms [−0.594, 0.150]. On reads TLS cost 0.029 ms [−0.022, 0.079] and pg_tde 0.037 ms [−0.007, 0.089]. T1 built L4 to L5 on the Isolation Forest, a ladder the deployed system does not run, so T1 gives no low-load write overhead for the deployed system. The audit entry on that ladder (L3-IF to L4) was equivalent on writes (−0.054 ms [−0.390, 0.297]) even though its span rose from 0.20 to 0.41 ms. It also added about 175 bytes of write-ahead log per order. CSRF cost 0.138 ms [−0.016, 0.294] on writes, and the JWT write step on that ladder, 0.004 ms [−0.155, 0.152], is equivalent but confounded with the booking change. The headers’ read BCa interval, [0.001, 0.080], excludes zero (note §).

At a margin of 10% of bare latency, revocation on reads is no longer equivalent: its 90% interval is [0.118, 0.191]. Four write steps become inconclusive: TLS [−0.149, 0.388], pg_tde [−0.307, 0.229], the audit entry [−0.359, 0.252] and CSRF [−0.002, 0.279].

The full system added 0.347 ms [0.315, 0.378] (paired *t*) per read, 26.5% [24.7, 29.8] (BCa), and moved the read 99th percentile from 2.23 to 2.71 ms (no interval computed). On the Isolation Forest ladder, L0 to L5 added 5.23 ms [5.12, 5.34] per order (paired *t*), 206.5% of the bare order, almost all of it from the Isolation Forest. The layers above the scorer added 0.131 ms, a figure without an interval that also contains the booking change. Writes from L0 to L3-GBDT rose by 0.572 ms [0.400, 0.744], 22.6%, a cumulative figure that includes the 0.49 ms scorer step.

None of the 19 negative controls in T1 showed a difference. Each unadjusted 95% paired-*t* interval includes zero, for the A/A pair L0 to L0b and for the read mix across steps that change only the write path. Only one of these cells is on the write mix, however, and the cells share blocks, so they bound the false-positive rate of write steps only loosely. Position in the block had no detectable effect: in a mixed model, its slope was 0.0011 ms [−0.0016, 0.0038] on reads and 0.0105 ms [−0.0045, 0.0256] on writes. Switching the timers off (T0) was equivalent on reads (−0.010 ms [−0.028, 0.011]) and on writes (−0.130 ms [−0.315, −0.003]; paired $p = 0.150$). The timers therefore cost at most about 0.32 ms per order, a bound measured only at L0 (Section 3.10.3).

**Forced decryption.** In T1b about 4.45 database pages per read request came from outside shared buffers, counted database-wide with background reads included and averaged over the four read endpoints, and the cost of pg_tde still did not resolve (Table 8). The L1 to L2 step, the only one that adds pg_tde, came to −0.027 ms [−0.133, 0.017], equivalent within the margin, against 0.037 ms with T1’s warm cache. Per such page that is −0.0060 ms [−0.0304, 0.0038], an interval that contains zero, and the negative estimate is no saving. It comes from block 7. In a post-hoc check without that block the L1 to L2 mean is +0.004 ms per read request; the block’s first two runs, L1 and L0b, read storage at 0.197 and 0.169 ms per page, against 0.082 to 0.111 ms in every run outside it. The block also pulls the upper limits down: without it they are 0.031 ms per read request and 7.1 µs per page rather than 0.017 ms and 3.8 µs, and a cost below these is not excluded.

The control is not clean at this resolution. L0 to L0b, the same configuration twice, came to 0.051 ms, within the margin (90% paired-$t$ interval [0.005, 0.098]). Holm does not reject it ($p = 0.149$), although its 95% BCa interval, [0.014, 0.118], excludes zero. That difference is 69% of the L0 to L1 step, which adds TLS (0.074 ms [0.035, 0.174], equivalent), so steps of this size cannot be told from run-to-run differences here.

**Table 8:** Read latency when part of the read mix is built to miss the buffer cache (T1b, 12 blocks, 48 config-runs, one worker, 25 read requests/s for 150 s). Shared buffers were 32 MB with no prewarm, and the 25% of the read mix that is `/stocks/{symbol}?before=` read cold pages from a database inflated by 525,600 one-minute bars for each of 22 symbols. Medians over blocks of the per-run mean read latency, in ms. Diff. is the mean over blocks of the paired difference (later minus earlier), so it is not the difference of the two medians, with a 95% BCa bootstrap interval over blocks. TOST at $\delta = 0.5$ ms on the 90% paired-$t$ interval (unadjusted); Holm over the three steps.

| Step | Earlier | Later | Diff. (ms) | 95% CI (ms) | TOST / Holm $p$ | Verdict |
| --- | --- | --- | --- | --- | --- | --- |
| L0→L0b (control)[§] | 1.803 | 1.830 | +0.051 | [+0.014, +0.118] | $1×10^{-9}$ / 0.149 | equivalent |
| L0→L1 (TLS 1.3)[§] | 1.803 | 1.866 | +0.074 | [+0.035, +0.174] | $2×10^{-8}$ / 0.116 | equivalent |
| L1→L2 (pg_tde) | 1.866 | 1.858 | −0.027 | [−0.133, +0.017] | $1×10^{-8}$ / 0.452 | equivalent |
| *Database pages read from outside shared buffers per read request, database-wide, median over blocks*[a] | | | | | | |
| L0 4.452 L0b 4.452 L1 4.452 L2 4.452 | | | | | | |
| *Cost per database page read*[b] | | | | | | |
| L1→L2 (pg_tde) | | | −0.0060 | [−0.0304, +0.0038] | – | – |

[a] `blks_read` over the measured window, database-wide and including background reads, divided by the requests of all four read endpoints; only the cold reads are built to miss. Every config-run had to reach 0.5 per read request (the `miss_ratio` gate): 0 of 48 attempts failed it, 0 runs were retried and 0 are unresolved. The lowest value in any run was 3.860. [b] In ms per database page counted in the row above: the mean over blocks of the L1→L2 difference in mean read latency, divided by the mean over blocks of that count, with a 95% BCa interval from resampling blocks jointly. The interval contains zero, so no cost per page was resolved, and the negative estimate is not a saving. [§] The BCa interval excludes zero; the Holm-adjusted paired-$t$ test does not reject.

**Login latency.** A login is mostly its password hash (Table 9). The mean `POST /login` at L0 took 42.30 ms at 5 logins per second, and one Argon2id verification timed alone averaged 39.17 ms (median 39.3 ms, Table 7), about 93% of that login, leaving about 3.1 ms for everything else the request does. The two figures come from different campaigns, so the share is an estimate. No step resolved from zero after Holm correction. L1 to L4.8 added 0.19 ms [−0.09, 0.56], equivalent on the paired-$t$ interval, although the BCa upper limit passes the margin. L4.8 to L5 added 0.11 ms [−0.26, 0.38] and is equivalent, as expected, since `POST /login` runs neither JWT verification nor the revocation lookup. L0 to L1 came to −0.29 ms [−0.51, −0.04] and is inconclusive, because TOST misses the margin ($p = 0.061$); the note to Table 9 gives the other two tests. It is not a saving from TLS, and because k6’s request time excludes connection setup and the handshake, it is not the cost of a handshake either.

**Table 9:** Login latency per step at 5 logins per second (T1L, 12 blocks, one worker, 60 s windows).[a] From and To are the mean latency of `POST /login` in the earlier and the later configuration, in ms. Difference = later minus earlier, paired within block, in ms and as a percentage of the bare L0 mean (42.30 ms), with a 95% BCa bootstrap interval over blocks. TOST at $\delta = 0.5$ ms on the 90% paired-$t$ interval; Holm-adjusted $p$ over the three steps (TOST $p$ is unadjusted). [‡]Equivalent on the paired-$t$ interval, but the 95% BCa interval passes the margin. [§]The BCa interval excludes zero; the Holm-adjusted test does not reject.

| Step | From | To | Diff. (ms) | % bare | 95% CI (ms) | TOST / Holm $p$ | Verdict |
|---|---:|---:|---:|---:|---|---|---|
| L0→L1 | 42.30 | 42.01 | −0.29 | −0.7 | [−0.51, −0.04] | 0.061 / 0.114 | inconclusive[§] |
| L1→L4.8 | 42.01 | 42.19 | +0.19 | +0.4 | [−0.09, +0.56] | 0.044 / 0.561 | equivalent[‡] |
| L4.8→L5 | 42.19 | 42.31 | +0.11 | +0.3 | [−0.26, +0.38] | 0.020 / 0.561 | equivalent |

[a]Every login runs one Argon2id verification (memory 65,536 KiB, 3 passes, parallelism 4, 32-byte hash, 16-byte salt), so one hash is the floor under every row. Every configuration also issues the token, inserts the session row and appends a `login` audit entry. L1→L4.8 adds pg_tde on those inserts, audit hashing, security headers and CSRF together. L4.8→L5 adds JWT verification and the revocation lookup, neither of which `POST /login` runs.

### 3.6. Results: Capacity Under Load

The sweep ran the LightGBM ladder on one application worker (Table 10 and Figure 5). Every capacity was set by a latency breach: no worker restarted, and no window that set a capacity breached through failed requests.

**Table 10:** Capacity per configuration with one application worker (T2), in requests/s on a $\sqrt{2}$ grid from 25 to 6,400, under the rule fixed before the sweep (Section 3.4.1). Each cell is the median over blocks 1 to 5;[a] where the blocks differ, the values of blocks 1 to 5 follow in parentheses.

| | p99 ≤ 50 ms | | p99 ≤ 20 ms | |
|---|---:|---:|---:|---:|
| **Configuration** | **Read** | **Write** | **Read** | **Write** |
| L0 | 1,600 | 1,131 | 1,600 | 1,131 |
| L0b | 1,600 | 1,131 (100[b], 1,131, 1,131, 1,131, 1,131) | 1,600 | 1,131 (100[b], 1,131, 1,131, 1,131, 1,131) |
| L1 | 1,600 | 1,131 | 1,600 | 1,131 |
| L2 | 1,600 | 1,131 | 1,600 | 1,131 |
| L3-IF | 1,600 | 141 | 1,600 | 141 |
| L3-GBDT | 1,600 | 800 (283[b], 800, 800, 800, 800) | 1,600 | 800 (283[b], 800, 800, 800, 800) |
| L4 | 1,600 | 800 (800, 800, 566[d], 800, 800) | 1,600 | 566 |
| L4.7 | 1,600 | 566 (400[c], 566, 566, 566, 566) | 1,600 | 566 (400[c], 566, 566, 566, 566) |
| L4.8 | 1,131 (1,131, 1,131, 1,600[e], 1,131, 1,131) | 566 | 1,131 (1,131, 1,131, 1,600[e], 1,131, 1,131) | 566 |
| L4.9 | 1,131 | 566 | 1,131 | 566 |
| L5 | 1,131 | 566 | 1,131 | 566 |

[a]The bootstrap interval of a median is a single value wherever the five blocks agree, and elsewhere equals the per-block range in parentheses. Block 3 ran in three sessions; two of its 187 config-runs completed on a second attempt after the first was cut off at a session break. [b]A stall below the knee in block 1: L0b at 141 r/s (per-second maximum above 50 ms in 19 of the 60 s, in two episodes) and L3-GBDT at 400 r/s (7 of 60 s). Higher rates in the same block held (L0b 200 to 1,131; L3-GBDT 566 and 800). Neither stall recurred in blocks 2 to 5, and their cause was not found: autovacuum timestamps do not explain them, and host-wide load averages cannot show contention on single cores. No CPU time was logged for the database beyond each autovacuum run’s own. [c]A stall at 566 r/s in block 1 (per-second maximum above 50 ms in 6 of 60 s). The same block also breached at 800 r/s, so block 1’s knee may simply lie one step lower than in blocks 2 to 5, with no stall at all. 566 r/s held in blocks 2 to 5. [d]L4 at 800 r/s lay close to the objective in every block: p99 40.6, 45.0, 48.8 and 39.4 ms in blocks 1, 2, 4 and 5 (held) and 57.1 ms in block 3 (breached, no dropped iteration). L4.7 missed 800 r/s in all five blocks (p99 1,044, 52, 1,216, 863 and 1,084 ms). [e]In block 3, L4.8 held 1,600 r/s (p99 4.4 ms, no dropped iteration) where blocks 1, 2, 4 and 5 were overloaded (p99 1.52 to 1.53 s); its cause was not identified.

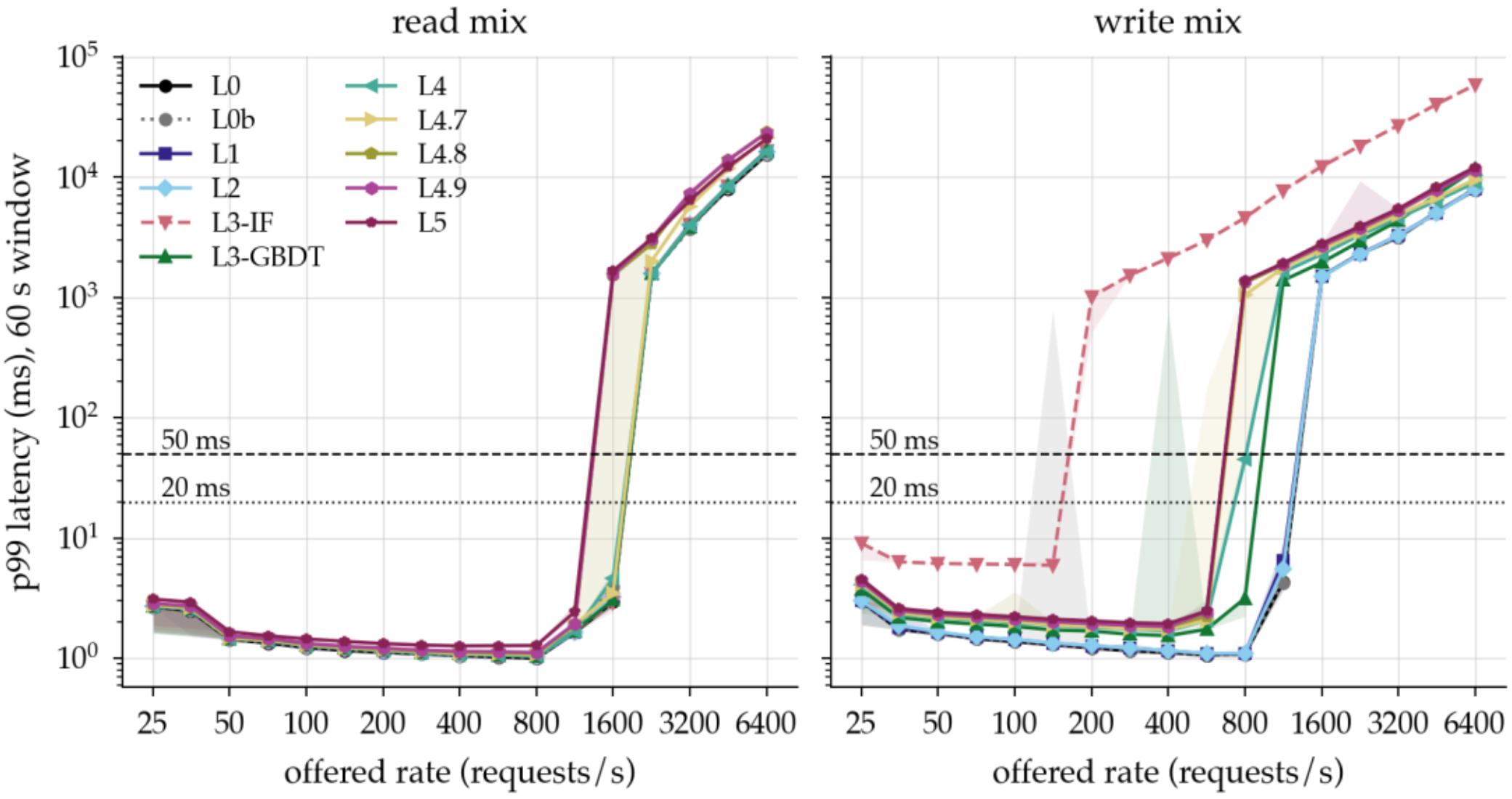

**Figure 5.** 99th-percentile latency against offered rate with one application worker (T2), both axes logarithmic. Each line is the median over the blocks that ran the cell (all five below the knee) and the shaded band their range; rates the runner skipped above a knee are not drawn. The dashed and dotted lines mark the 50 and 20 ms objectives. Colours follow the ladder order L0 to L5, keyed once in the read panel for both panels; L0b is dotted and L3-IF, which branches off L2, dashed. The isolated peaks in the write bands are the three block-1 stalls (notes b and c of Table 10).

**Read mix.** L0 to L4.7 held 1,600 r/s (99th percentile 2.4 to 5.7 ms), and L4.8 to L5 held 1,131 r/s. Above the knee, completed throughput gives only the direction of each layer’s cost: at 2,263 r/s it fell at each step from the headers to revocation, reaching 1,075 r/s at L5. L4.7 completed 1,335 r/s at that rate yet held 1,600 r/s.

**Write mix.** On writes, L0 to L2 held 1,131 r/s, L3-GBDT and L4 held 800, L4.7 to L5 held 566, and L3-IF held 141 r/s. Three block-1 values fall below those of blocks 2 to 5: L0b at 100 r/s, L3-GBDT at 283 r/s and L4.7 at 400 r/s (notes b and c of Table 10).[1] None of them sets a median, which in each case equals the value of blocks 2 to 5. The L0b value matters most: L0 held 1,131 r/s in every block, so the sweep’s A/A control failed on writes in block 1. The L3-GBDT stall also gives block 1 an apparent rise of 517 r/s at the audit chain, from 283 to 800 r/s.

[1] The breaches that set them had 99th percentiles of 785, 787 and 178 ms, with 78, 212 and 6 dropped iterations.

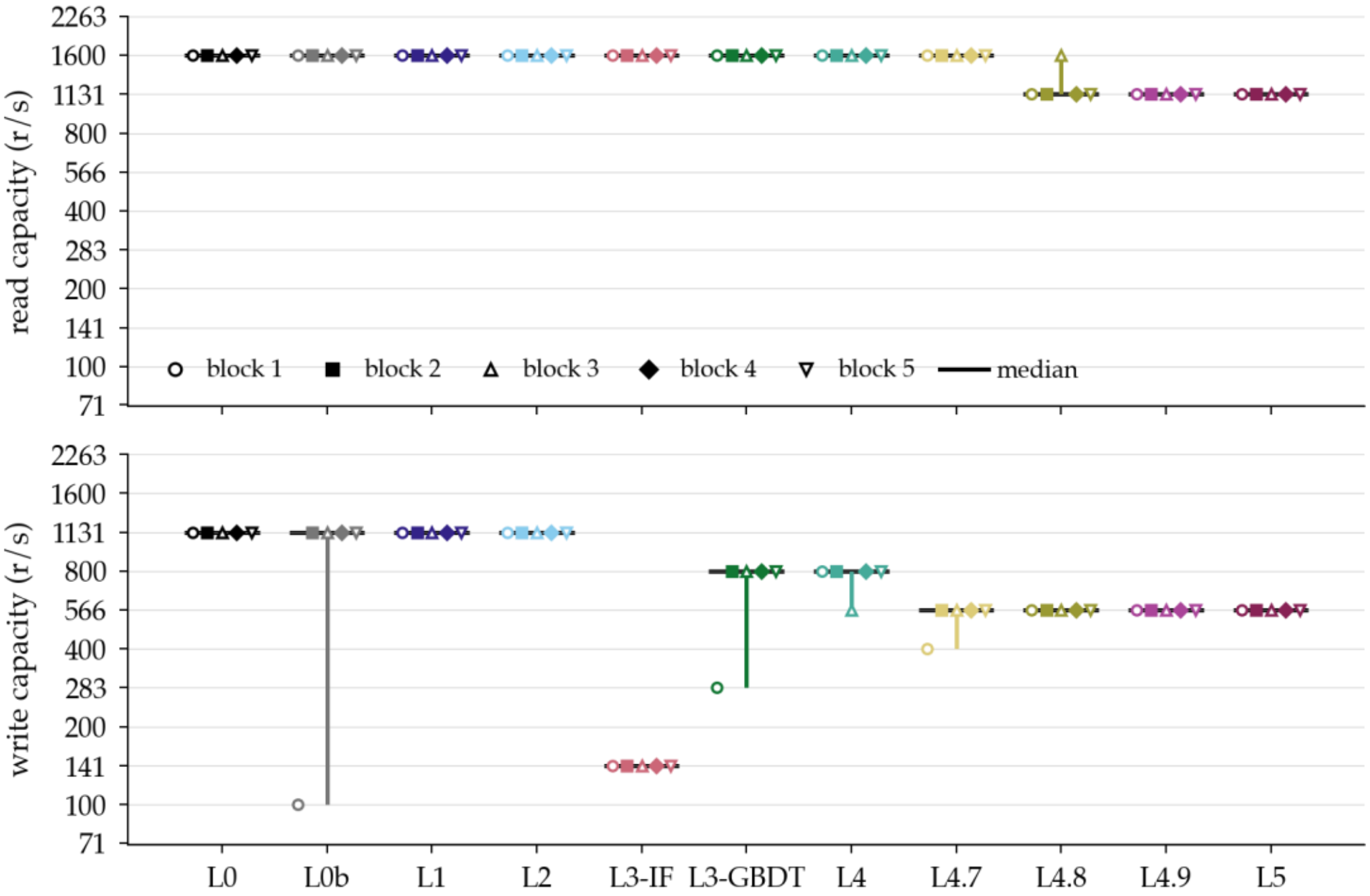

**Figure 6.** Capacity per configuration at the p99 ≤ 50 ms objective with one application worker (T2), read mix above and write mix below, on the $\sqrt{2}$ grid of offered rates. The five markers of each configuration are blocks 1 to 5 from left to right, the vertical line is their range and the black bar is the median reported in Table 10.

**Capacity costs.** On reads, CSRF validation and JWT verification together cost one grid step, 469 r/s, in every block. In four blocks the step fell at CSRF validation and in block 3 at JWT verification, so the median charges it to CSRF validation and gives JWT verification no read cost. On writes, LightGBM cost 331 r/s. The Isolation Forest cost 990 r/s against L2 and 659 r/s against LightGBM, but only 142 r/s in block 1, where LightGBM’s own value was low. On this grid a one-step cost places the loss anywhere from about zero to two grid steps (up to about 50%), and a zero cost in Table 19 cannot exclude a loss of up to about 29%. The medians also hide five cells (Figure 6): the three block-1 stalls, and in block 3 L4 on writes and L4.8 on reads.

The write fall from 800 to 566 r/s between L3-GBDT and L4.7 comes at the headers in the median (Table 19) and in blocks 2, 4 and 5, and at the audit chain in block 3. In block 1, stalls set both costs: the headers cost 400 r/s, and the audit chain shows the 517 r/s rise described above. The attribution is fragile. L4’s 99th percentile at 800 r/s lay close to the objective in every block (note d of Table 10). At the 20 ms objective the step falls at the audit chain in blocks 2 to 5. Above the knee, orders queue on the audit-chain lock: 7.2 to 8.3 ms per order at 1,600 r/s at L4 to L5, against 0.09 to 0.10 ms at 25 r/s.

Verifying the chain is an offline job, timed here on a throwaway server with a plain heap table, so without pg_tde. Its time grew close to linearly with the log, from 0.611 s for 100,000 rows to 6.18 s for 1,000,000, about 162,000 rows per second (log-log slope 1.011; Table 11). Memory grew with it, to 1,425 MiB at the largest level, because the verifier loads every row before checking any.

**Table 11:** Recomputing the whole audit chain with `verify_chain` as the log grows, on a throwaway PostgreSQL server: median of 4 runs at each level, the first of 5 dropped as warm-up.[a] Every run at every level reported a valid chain.

| Audit rows | Verification (s) | Fetch (%) | Recomputation (%) | Peak RSS (MiB) | Rows/s |
| ---: | ---: | ---: | ---: | ---: | ---: |
| 1,000 | 0.00571 | 25.3 | 73.8 | 37 | 175,000 |
| 10,000 | 0.0604 | 25.1 | 70.5 | 50 | 166,000 |
| 100,000 | 0.611 | 27.5 | 69.9 | 175 | 164,000 |
| 1,000,000 | 6.18 | 28.4 | 69.7 | 1,425 | 162,000 |

[a]Time grew close to linearly with the log: a least-squares line through the four log-log points has slope 1.011 (1 is linear), and rows verified per second fell by 7.6% from the smallest level to the largest. Fetch is one timed read of the rows and recomputation the median of `verify_rows` on those rows, each as a share of the verification median; the remainder is not attributed. Peak RSS is the client process’s lifetime high-water mark across the levels, and the whole log is loaded into memory. Plain heap table without pg_tde, with `shared_buffers=8GB`, on CPU set 2-5,-29 (8 logical CPUs shared by the client and the server). The campaigns left that set to the operating system and other sessions on the host use it; the load on it during the run was not recorded.

**Login capacity.** Under the 500 ms objective L0 and L5 each held 32 logins per second, so the full stack cost nothing at this doubling grid’s resolution, in the one block that ran (Table 12). Every login at that rate met the objective (99th percentile 53.2 ms at L0 and 53.7 ms at L5). At 64 per second the server fell behind, serving 47.6 logins per second at L0 and 47.7 at L5 over seconds 10 to 59, so the knee lies between 32 and about 48. The cause of that limit was not isolated. One worker’s read and write capacities at L5 are about 35 and 18 times the login capacity (about 50 and 35 at L0), but they are held to an objective ten times tighter, so the ratios compare differently defined limits.

**Table 12:** Login capacity per configuration with one application worker (T2L, one block), in logins/s on a doubling grid from 1 to 64, 60 s windows, under the capacity rule of Section 3.4.1 with the login objective: the highest offered rate that held p99 ≤ 500 ms with no dropped iteration, failed request or worker restart, and no breach at any lower rate. With one block each value is a single grid point and has no interval. At the breached rate k6 holds at most 256 logins in flight, so the p99 is the latency of a queue bounded at that number and depends on the cap, as does the count of dropped iterations. The logins within the objective are those of the first seconds, before the queue formed.

| Configuration | Capacity | Rates breached | At the breached rate |
| :--- | ---: | ---: | :--- |
| L0 | 32 | 64 | p99 5,434 ms and 731 dropped iterations at the virtual-user cap; 47.6 logins/s served over seconds 10 to 59; 2.5% of logins within the objective, all within 2 s of the first login |
| L5 | 32 | 64 | p99 5,444 ms and 732 dropped iterations at the virtual-user cap; 47.7 logins/s served over seconds 10 to 59; 2.3% of logins within the objective, all within 1 s of the first login |
| Cost L0→L5 | 0 | – | – |

## 3.7. Results: Capacity with More Workers

With four and eight workers, the median capacity rose three or four grid steps up to the scorer and at most two from the audit chain upwards (Table 13 and Figure 7). L0 on reads went from 1,600 to 4,525 r/s. From the audit chain upwards, write capacities flatten: L4 and L5 held 1,131 r/s with four workers in every block, and with eight L5 stayed there while L4 held 1,600 r/s in blocks 2 and 3 (Figure 8). Write capacity rose least from the audit chain upwards in two of the three blocks at each worker count, block 2 being the exception at both. Each value is the median of three blocks, and a one-step difference from a one-worker median is within the spread of the blocks. The L0 to L2 rows show that spread: their median costs are zero or a rise, on block values from −1,875 to 1,325 r/s.

**Table 13:** Capacity with 1, 4 and 8 application workers at the p99 ≤ 50 ms objective (Section 3.4.1), in requests/s on a $\sqrt{2}$ grid from 25 to 6,400, and the capacity cost of each step. The 1-worker values are the T2 medians over five blocks (Table 10). The 4- and 8-worker values are medians over the three T3 blocks (510 config-runs), with the values of blocks 1 to 3 in parentheses where the blocks differ.[a]

| | Read mix, workers | | | Write mix, workers | | |
|---|---|---|---|---|---|---|
| **Configuration** | **1 (T2)** | **4** | **8** | **1 (T2)** | **4** | **8** |
| L0 | 1,600 | 4,525 (4,525, 4,525, 3,200) | 4,525 (4,525, 4,525, 6,400) | 1,131 | 3,200 | 3,200 (3,200, 2,263, 4,525) |
| L2 | 1,600 | 4,525 (3,200, 4,525, 4,525) | 6,400 (4,525, 6,400, 6,400) | 1,131 | 3,200 (3,200, 2,263, 3,200) | 3,200 (4,525, 3,200, 3,200) |
| L3-GBDT | 1,600 | – | – | 800 | 2,263 | 3,200 |
| L4 | 1,600 | 2,263 (1,600, 2,263, 2,263) | 1,600 (3,200, 1,600, 1,600) | 800 | 1,131 | 1,600 (1,131, 1,600, 1,600) |
| L5 | 1,131 | 1,131 (1,131, 1,131, 1,600) | 1,131 | 566 | 1,131 | 1,131 |
| *Capacity cost of the step*[b] | | | | | | |
| L0→L2 | 0 | 0 (1,325, 0, −1,325) | 0 (0, −1,875, 0) | 0 | 0 (0, 937, 0) | −937 (−1,325, −937, 1,325) |
| L2→L3-GBDT | | | | 331 | 937 (937, 0, 937) | 0 (1,325, 0, 0) |
| L3-GBDT→L4 | | | | 0 | 1,132 | 1,600 (2,069, 1,600, 1,600) |
| L2→L4 | 0 | 2,262 (1,600, 2,262, 2,262) | 4,800 (1,325, 4,800, 4,800) | | | |
| L4→L5 | 469 | 663 (469, 1,132, 663) | 469 (2,069, 469, 469) | 234 | 0 | 469 (0, 469, 469) |

[a]T3 ran L0, L2, L4 and L5 on both mixes and L3-GBDT on the write mix only (–: not run). Every first breach had p99 above the objective; 14 of the 51 also had dropped iterations. In 3 of the 54 block values the capacity is the top of the grid, 6,400 r/s, so the true value may be higher. [b]Fall in capacity from the earlier configuration: the median of the paired per-block costs, here the median of the differences and not the difference of the medians, with the per-block values in parentheses where they differ; for one worker, the T2 median of the per-block changes. Reads skip the scorer and the audit chain, so those rows have no read cost; on writes, L2→L4 would be the sum of the two rows above it and is left blank. A negative cost is a rise.

Lock note. Audit-chain lock at the first breach of the write mix, per block, from the sampled orders. L5 at 1,600 r/s: the mean hold bounds one chain at 1,643 to 1,797 orders/s, and request p99 reached 1,369 to 5,263 ms while the wait’s p99 stayed at 12.8 to 30.6 ms (not the same requests). L4 with eight workers, blocks 2 and 3: the offered rate times the mean hold was 64% at the 1,600 r/s held and 125% at the 2,263 r/s where it first breached, where the orders completed kept the lock 85 to 86% busy. The four L4 cells that first breached at 1,600 r/s: lock 69 to 79% busy, median wait 0.34 to 1.99 ms, wait p99 9.0 to 9.6 ms.

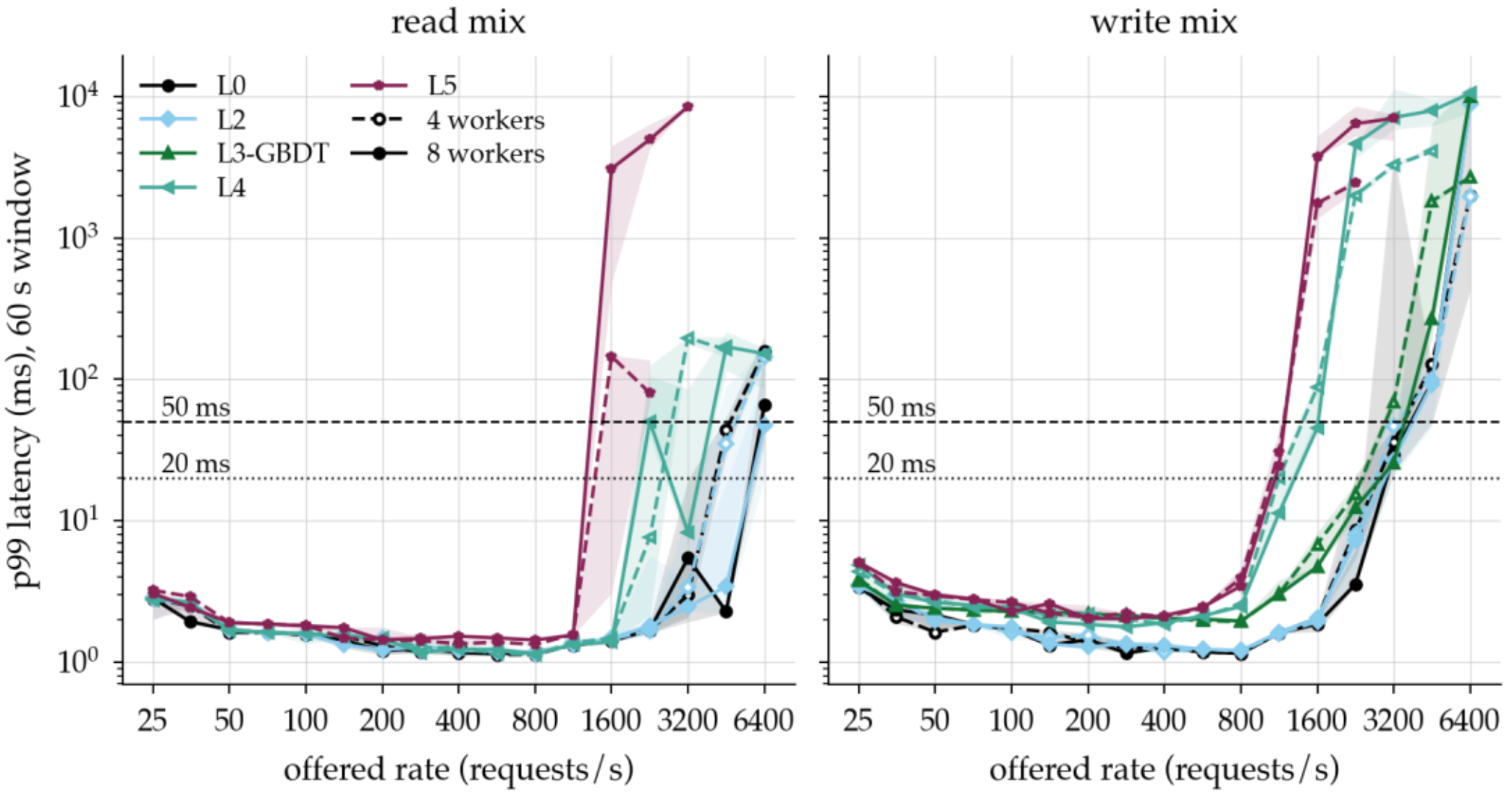

**Figure 7.** 99th-percentile latency against offered rate with four application workers (dashed lines, open markers) and eight (solid lines, filled markers). Each point is the median of the three 60 s windows, one per block, and the band spans the blocks. Only rates that all three blocks ran are drawn, because runs above the knee were skipped. Colours follow Figure 5; the key in the read panel holds for both panels. The dashed and dotted lines mark the 50 and 20 ms objectives.

The lower part of Table 13 gives the cost of each step. Only the scorer (L2 to L3-GBDT) and the audit chain (L3-GBDT to L4) are single layers. L0 to L2 spans TLS and encryption at rest, L2 to L4 spans the two layers that reads skip, and L4 to L5 spans four. Each cost is the median of the paired per-block costs. At the 50 ms objective the scorer cost 331 r/s with one worker, 937 r/s with four (one grid step in blocks 1 and 3, none in block 2) and nothing with eight (one step in block 1 only). At the 20 ms objective it cost no step with four or eight workers in any block, and L4 held 1,600 r/s on reads with eight in every block. On writes, the loss above the scorer moved with more workers from the four layers above L4 (L4.7 to L5) to the audit chain: L3-GBDT to L4 cost 1,132 r/s with four workers in every block and a median of 1,600 r/s with eight, and L4 to L5 nothing with four and a median of 469 r/s with eight.

That reading rests on a failed control: the read span L2 to L4 is a negative control, since both its layers act on writes only and a run's measured read and write windows do not overlap. With one worker it passed, at no cost in any of T2's five blocks. With more workers it failed in all three blocks: by two grid steps with four workers in each block, and by one, four and four with eight, where L2's 6,400 r/s in blocks 2 and 3 is the top of the grid, so those two losses are lower bounds. In block 2 L4 missed the objective by 0.41 ms at 2,263 r/s and held 3,200 r/s, so by the highest rate held that loss is two steps. No cause was identified, and the warm-up writes that precede L4's measured reads, which go through the hashed chain there, were not ruled out. In the median the failure is at least as large as the audit chain's write loss, and in block 1 with eight workers it is smaller (one step against three), so three blocks cannot separate an audit-chain effect from whatever moved the reads, and the flattening is not attributed to the chain.

Orders do queue at the audit-chain lock (Section 3.6); that this queue sets the write capacity stays a hypothesis. At every rate a configuration held, the median wait recorded on sampled orders was 0.08 to 0.22 ms, close to the uncontended call, although its p99 was already 6.1 to 9.0 ms at 1,131 r/s. All six L5 write capacities first breached at 1,600 r/s, where the median wait had risen to 6.4 to 7.8 ms. The mean time the lock was held there would bound one chain only just above that rate. The orders completed kept the lock 69 to 85% busy; serving the offered rate would have taken 89 to 97% of its time. For L4 with eight workers, the offered rate times the mean hold passed 100% between the rate it held in blocks 2 and 3 and the rate where it first breached, and in the four L4 cells that first breached at 1,600 r/s the lock was not saturated (per-block values in the lock note of Table 13). The recorded wait cannot settle whether this queue sets the capacity, because its timer starts only once an order holds one of the eight database connections per worker. Time queued for a connection falls outside it, and at L5’s first breach request p99 rose far above the wait’s p99, though these are not the same requests. L5 held 1,131 r/s on reads with one worker and, in the median, with four and eight, which points to a limit outside the application workers that was not identified.

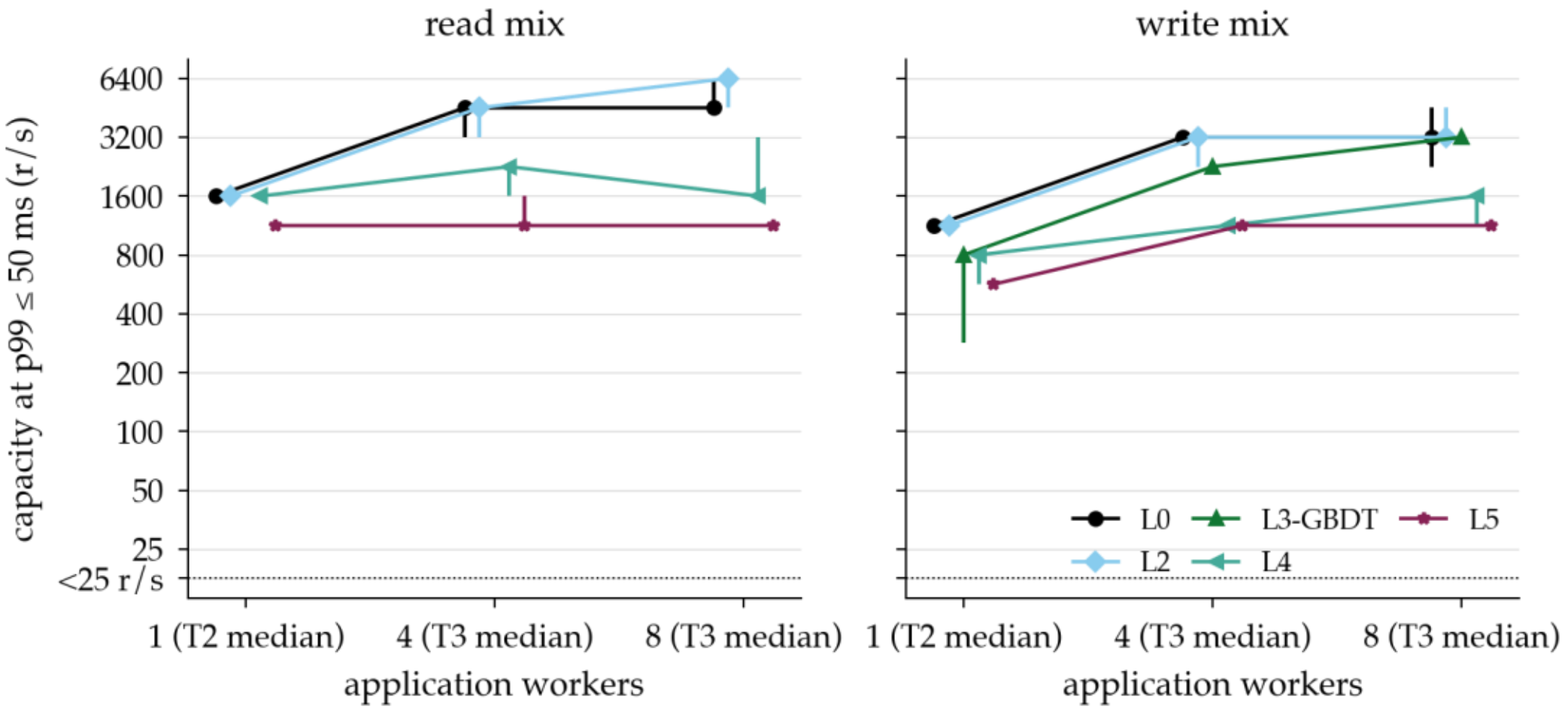

**Figure 8.** Capacity at the p99 ≤ 50 ms objective against the number of application workers, read mix left and write mix right. The one-worker point is the T2 median over five blocks and the four- and eight-worker points are T3 medians over three, each with a vertical bar for the block range where the blocks differ. Markers are offset sideways so that equal values stay visible, and colours follow Figure 5. The dotted line at the foot of the axis is where a capacity below 25 r/s would be drawn; no cell fell there.

### 3.8. Results: Detection Quality and Explanations

Detection was evaluated on two labelled sets, both offline at commit `f732d4d`, with one thread, on the server that ran the benchmarks (`gpu-node2`). The first is a synthetic stream and the only source of the explanation results. It has 22 assets of 90 daily points, with prices from geometric Brownian motion and ten injected events of three patterns (pump-and-dump, insider trading, spoofing). The spoofing pattern is only a price-series proxy (Section 2.1): four days alternating 5% above and below the starting price with 1.3 times its volume. Windows of 30 points give 1,342 windows. Of these, 254 (18.9%) are positive, which is the stream’s prevalence; no resampling is applied.

Overlapping windows leak under a random split: in one such split of an earlier synthetic set, 146 of 150 test windows overlapped a training window. The split here therefore assigns each event to one fold and purges negatives that share raw points across folds. That leaves 571 training windows (101 positive, four events), 258 validation (75, three) and 289 test (78, three), with 224 negatives purged. Purging removes negatives only, so the 1,118 remaining windows are richer in positives. The test fold is 27% positive against the stream’s 18.9%, so its area under the precision-recall curve (PR-AUC, computed as average precision) should exceed the stream’s own, which was not measured. The shared top-$k$ threshold is frozen on the validation fold. LightGBM early-stops on that same fold, so it has in effect seen it.

**Table 14:** Detection on the synthetic test fold (289 windows, 78 positive, three events). Below each value, the 2.5th and 97.5th percentiles of a cluster bootstrap; with three test events these describe spread and are not 95% coverage intervals. Hyperparameters are in Listing A4 (Appendix A). IF is Isolation Forest, LOF Local Outlier Factor and OCSVM a one-class support vector machine.

| Model | Training | Alerts | Precision | Recall | F1 | ROC-AUC | PR-AUC |
| --- | --- | --- | --- | --- | --- | --- | --- |
| IF | label-free | 49 | 0.939 | 0.590 | 0.724 | 0.924 | 0.860 |
| | | | [0.750, 0.987] | [0.206, 0.926] | [0.336, 0.961] | [0.790, 0.987] | [0.588, 0.981] |
| LOF | normals only | 53 | 0.830 | 0.564 | 0.672 | 0.828 | 0.741 |
| | | | [0.522, 0.946] | [0.206, 0.917] | [0.323, 0.909] | [0.636, 0.971] | [0.468, 0.935] |
| OCSVM | normals only | 44 | 0.955 | 0.538 | 0.689 | 0.855 | 0.812 |
| | | | [0.750, 1.000] | [0.118, 0.944] | [0.207, 0.962] | [0.678, 0.998] | [0.507, 0.997] |
| LightGBM | labels | 44 | 0.909 | 0.513 | 0.656 | 0.976 | 0.930 |
| (deployed) | | | [0.632, 1.000] | [0.118, 0.861] | [0.203, 0.907] | [0.931, 0.999] | [0.745, 0.997] |
| Random Forest | labels | 43 | 0.930 | 0.513 | 0.661 | 0.987 | 0.956 |
| (reference) (Breiman, 2001) | | | [0.545, 1.000] | [0.088, 0.972] | [0.161, 0.963] | [0.950, 1.000] | [0.724, 0.999] |

The synthetic data do not rank the models. The supervised models have the highest PR-AUC point estimates (Table 14), but the ranges beneath them all overlap. Those ranges come from resampling three test events, which allows only ten distinct event combinations. Every model caught all three test events (event recall 1.0). Window recall stays between 0.51 and 0.59, and F1 does not follow PR-AUC. The threshold explains both: it budgets alerts at the training prevalence (0.177), while the test fold’s is 0.27. With 43 to 53 alerts for 78 positives, no model could exceed recall 0.68.

In live order flow, abuse is likely to be far rarer than one window in five, and at a fixed recall precision falls with prevalence (Saito & Rehmsmeier, 2015). The precision in Table 14 therefore overstates precision at a deployment prevalence. Table 15 shows by how much, computed from the measured true- and false-positive rates at each model’s frozen threshold. Precision at a given prevalence is the true-positive rate times that prevalence, divided by the same product plus the false-positive rate times the share of negatives. On the synthetic fold, precision of 0.830 to 0.955 at the fold’s own 27.0% falls to between 0.118 and 0.365 at 1% and between 0.013 and 0.054 at 0.1%. No model keeps a usable precision at 0.1%, where more than nine alerts in ten would be false, and at 1% most alerts would still be false for every model. OCSVM’s 0.365 and 0.054 rest on 2 false positives among 211 negatives and IF’s 0.295 and 0.040 on 3.

**Table 15:** Precision at a stated prevalence on the synthetic test fold (289 windows, 78 positive, three events), at the same frozen thresholds as Table 14.[a] IF is Isolation Forest, LOF Local Outlier Factor and OCSVM a one-class support vector machine.

| | | | **Precision at prevalence** | | |
|---|---|---|---|---|---|
| **Model** | **Recall** | **FPR** | **Fold (27.0%)** | **1%** | **0.1%** |
| IF | 0.590 | 0.014 | 0.939 | 0.295 | 0.040 |
| LOF | 0.564 | 0.043 | 0.830 | 0.118 | 0.013 |
| OCSVM | 0.538 | 0.009 | 0.955 | 0.365 | 0.054 |
| LightGBM (deployed) | 0.513 | 0.019 | 0.909 | 0.215 | 0.026 |
| Random Forest (reference) | 0.513 | 0.014 | 0.930 | 0.267 | 0.035 |

[a]Precision at prevalence $\pi$ is $\mathrm{TPR}\cdot\pi / (\mathrm{TPR}\cdot\pi + \mathrm{FPR}\cdot(1-\pi))$, with the true positive rate (TPR, the recall) and the false positive rate (FPR) measured at one frozen threshold on the same test windows; at the fold’s own prevalence it equals the observed precision. Every model uses the same threshold rule: flag the $k$ highest-scoring windows of the validation fold, with $k$ the training prevalence times the validation size, then freeze the score at that rank and apply it unchanged to the test fold. The formula assumes TPR and FPR carry over to a stream at the stated prevalence, which was not measured. FPR rests on 2 to 9 false positive windows among 211 negatives, and TPR on three events, so the columns show the size of the fall and do not order the models. No column has an interval.

The second set is real and covers one abuse pattern. Its 318 test events are the announced cryptocurrency pump-and-dump events on Binance in the Sapienza list (La Morgia et al., 2023) (1,110 rows, 520 on Binance, merged to 318). The 8,013 events kept from the larger Bristol list (Clough & Edwards, 2023) serve only for fitting and thresholding, by the same frozen top-$k$ rule. The two supervised models saw every training row, while LOF and OCSVM saw at most 20,000 normal rows and IF drew 256 samples per tree. Prices are one-minute Binance bars in windows of 30, described by four features, without time of day. Each test event is matched with negative days of the same pair, unannounced in either list, which does not show they were free of manipulation. All 86,814 test rows (Table 16) come from the Sapienza events and their negative days. The prevalence, 14.3% of rows, is one in seven by construction and is no estimate of how often pumps occur in a market.

**Table 16:** Detection on the real pump-and-dump test fold: 86,814 rows (86,219 distinct windows) of 30 one-minute bars, 12,402 positive (14.3% of rows, 14.4% of distinct windows), 318 Sapienza events, with the models fitted on the Bristol events.[a] Below each value of precision, recall, F1, ROC-AUC, PR-AUC and event recall, the 2.5th and 97.5th percentiles of 1,000 cluster-bootstrap draws (events and negative time blocks resampled separately); the false positive rate (FPR) and precision at a stated prevalence have no interval. IF is Isolation Forest, LOF Local Outlier Factor and OCSVM a one-class support vector machine.

| | | | | | | | | | | Precision at | |
|---|---|---|---|---|---|---|---|---|---|---|---|
| **Model** | **Training** | **Alerts** | **Precision** | **Recall** | **F1** | **ROC-AUC** | **PR-AUC** | **Event recall** | **FPR** | **1%** | **0.1%** |
| IF | label-free | 14,495 | 0.737 | 0.862 | 0.795 | 0.964 | 0.877 | 0.994 | 0.051 | 0.145 | 0.017 |
| | | | [0.711, 0.763] | [0.837, 0.887] | [0.774, 0.815] | [0.955, 0.971] | [0.856, 0.896] | [0.984, 1.000] | | | |
| LOF | normals | 17,580 | 0.503 | 0.713 | 0.589 | 0.871 | 0.632 | 0.997 | 0.117 | 0.058 | 0.006 |
| | only | | [0.485, 0.521] | [0.677, 0.745] | [0.567, 0.611] | [0.854, 0.885] | [0.594, 0.669] | [0.991, 1.000] | | | |
| OCSVM | normals | 18,654 | 0.490 | 0.736 | 0.588 | 0.855 | 0.761 | 0.969 | 0.128 | 0.055 | 0.006 |
| | only | | [0.466, 0.515] | [0.702, 0.774] | [0.562, 0.615] | [0.833, 0.878] | [0.729, 0.794] | [0.947, 0.984] | | | |
| LightGBM | labels | 14,554 | 0.775 | 0.910 | 0.837 | 0.982 | 0.904 | 0.972 | 0.044 | 0.173 | 0.020 |
| (deployed) | | | [0.745, 0.804] | [0.885, 0.933] | [0.816, 0.857] | [0.977, 0.987] | [0.879, 0.927] | [0.953, 0.987] | | | |
| Random Forest | labels | 14,261 | 0.771 | 0.887 | 0.825 | 0.976 | 0.904 | 0.978 | 0.044 | 0.170 | 0.020 |
| (reference) | | | [0.745, 0.798] | [0.862, 0.911] | [0.805, 0.844] | [0.969, 0.981] | [0.885, 0.923] | [0.959, 0.994] | | | |

[a] Fitted on 1,748,616 training rows (LOF and OCSVM on at most 20,000 normal ones, Isolation Forest on 256 samples per tree) and thresholded on 437,623 validation rows, both drawn from the 8,013 Bristol events, by the rule of Table 15, then frozen. No Bristol window shares a pair-day with the test fold. The fold’s prevalence is set by the build: each event has 39 positive windows and 6 negative days of the same pair at the same clock span, at least 24 h from any announced time, so 1 row in 7 is positive. Of the negative windows, 595 are listed twice, because two events on one pair drew the same negative day; every metric counts rows, so those windows count twice. Precision at 1% and 0.1% applies the formula of Table 15 to the FPR on those matched negatives. The full-day test file (6,601,749 rows, prevalence 0.19%) was not evaluated, so no FPR was measured at a low prevalence.

Against the synthetic fold, the order of the PR-AUC point estimates, which three synthetic events could not support, reappears. Random Forest and LightGBM tie to three decimals at 0.904, with IF at 0.877, OCSVM at 0.761 and LOF at 0.632. With 318 events the intervals do separate groups. Those of the first three overlap, OCSVM’s lies below them and LOF’s below OCSVM’s, although no paired difference was tested and the separation is not free of the difference in training samples. The F1 point order, no better supported on three events, does not carry over. IF has the highest F1 on the synthetic fold and LightGBM the lowest, whereas here LightGBM has the highest (0.837) and OCSVM the lowest (0.588). Event recall runs from 0.969 to 0.997, a narrow range in which LOF, the weakest model by PR-AUC, is highest, as each event offers 39 overlapping positive windows and one flagged window is enough.

Computed again from the measured true- and false-positive rates, precision of 0.490 to 0.775 at the fold’s 14.3% falls to 0.055 to 0.173 at 1% and 0.006 to 0.020 at 0.1%. At 1% most alerts would still be false for every model, but the tree-based models stay well above the other two. None of these values has an interval, so that gap carries no stated uncertainty, and the gap between LightGBM and Random Forest is too small to read as an order. At 0.1% more than nine alerts in ten would again be false for every model. Those false-positive rates come from matched negatives. The set covers one asset class on one exchange, and each model was fitted once on one split. Its labels are announcements, so an unannounced pump in a negative window would count against the model. Scoring was offline over fixed windows, which gives no event-to-alert latency.

Each alert is explained by zero-out perturbation: every feature in turn is set to a baseline, and the absolute score changes are normalised to sum to one. Four checks, fixed before the run, test this attribution offline on the synthetic test-fold alerts of LightGBM and IF, with zero and training-median baselines (Table 17). Deletion faithfulness is the area over the perturbation curve (AOPC), the mean score drop as features are deleted in attributed order, minus its mean over 100 random orders (Samek et al., 2017). Agreement compares each ranking with exact interventional Shapley values (Lundberg & Lee, 2017) over all 32 coalitions and 100 training rows. It is scored by Spearman’s $\rho$, the correlation of the two rankings, and by the share of alerts with the same top feature. Stability uses Kendall’s $\tau$, the share of feature pairs ordered alike minus the share ordered oppositely, over 20 retrained seeds and 20 draws of 1% input noise.

**Table 17:** Zero-out perturbation attribution on synthetic test-fold alerts. AOPC gaps are in each model’s own score units and cannot be compared across models; their intervals resample alerts within three events and are optimistic. The five-step gap includes the deletion of constant time of day; the four-feature gap omits it. Kendall $\tau$ runs from −1 to 1; L1 change runs 0 to 2. Plausibility: share of true-positive alerts whose top feature (top-1) or one of two top features (top-2) is expected (momentum or volatility for pump-and-dump; volume change or momentum for insider trading; volatility or range for spoofing); a random ranking scores 0.50 at top-1 and 0.83 at top-2. Each plausibility row comes from one test event.

| | **LightGBM (deployed)** | | **Isolation Forest** | |
| --- | --- | --- | --- | --- |
| **Measure** | **zero** | **median** | **zero** | **median** |
| Alerts explained | 44 | 44 | 49 | 49 |
| AOPC gap vs random order, five steps | 0.147 | 0.148 | 0.019 | 0.038 |
| 95% interval | [0.141, 0.153] | [0.141, 0.153] | [0.015, 0.024] | [0.033, 0.042] |
| AOPC gap vs random order, four active features | 0.133 | 0.134 | 0.012 | 0.025 |
| 95% interval | [0.125, 0.138] | [0.126, 0.139] | [0.007, 0.018] | [0.019, 0.030] |
| Spearman $\rho$ vs exact Shapley | 0.93 | 0.93 | 0.44 | 0.63 |
| Top-1 agreement with Shapley | 1.00 | 1.00 | 0.53 | 0.82 |
| Kendall $\tau$ across 20 seeds | n/a | n/a | 0.47 | 0.48 |
| Kendall $\tau$ under 1% noise | 0.98 | 0.98 | 0.93 | 0.89 |
| Largest L1 change under noise | 2.00 | 2.00 | 0.92 | 0.42 |
| Pump-and-dump top-1 / top-2 | 0.00 / 1.00 | 0.00 / 1.00 | 0.63 / 0.89 | 0.63 / 0.91 |
| true-positive alerts | 31 | 31 | 35 | 35 |
| Insider trading top-1 / top-2 | 0.00 / 1.00 | 0.00 / 1.00 | 0.86 / 0.86 | 1.00 / 1.00 |
| true-positive alerts | 4 | 4 | 7 | 7 |
| Spoofing top-1 / top-2 | 1.00 / 1.00 | 1.00 / 1.00 | 0.00 / 1.00 | 0.00 / 0.75 |
| true-positive alerts | 5 | 5 | 4 | 4 |

LightGBM’s rankings track its score: both AOPC intervals exclude zero on these alerts. They agree closely with exact Shapley values and share the top feature on every alert. That compares two attribution methods on one model, though; the injected ground truth enters only the plausibility check below. Seed stability does not apply, since LightGBM without bagging ignores its seed. Under 1% noise the rankings were stable on average (Kendall $\tau$ 0.98), yet in at least one alert and draw the noise moved the whole attribution to another feature (largest L1 change 2.00). The IF rankings agree only moderately across seeds, so its explanations depend on the training seed.

LightGBM fails the plausibility check for two of the three patterns. Pump-and-dump and insider trading each have a single test event, and for both its top feature was never an expected one, against 0.50 for a random ranking. Its top two always included one, only modestly above the random 0.83. For spoofing, the top feature was an expected one in 5 of 5 alerts. The cause is open: LightGBM may rely on features other than those the patterns were built to move, or the attribution may be at fault, and Shapley agreement cannot separate the two. The expectation itself may also be wrong. The expected features were set by judgement from how each pattern was built, rather than derived from what each injection moves most.

## 3.9. Security Assessment of the Earlier Prototype

ZAP (Zed Attack Proxy) 2.17.0 (ZAP Dev Team, n.d.) actively scanned the earlier prototype (Table 18) with one thread and 150 ms between requests, using a trader session whose cookies ZAP’s Replacer add-on injected. The prototype differs from v2 in storage, detector and server code, and in its rate limit (10 requests per second per address, burst 20, answered with 503). Its CSRF middleware reads the token only from an `x-csrftoken` header, which the Replacer did not add. Every POST was therefore rejected with 403 before routing, and the attacks covered GET requests only. The scan report records no status codes, so this is inferred from the code. The 17 of 506 logged requests answered 503 (3.4%) probably came from the spider, which was not throttled.

**Table 18:** ZAP alerts from the active scan of the earlier prototype.

| ZAP ID | Alert | Risk | Instances[a] | Status |
| --- | --- | --- | --- | --- |
| 10202 | No anti-CSRF token (`/logout` form) | Medium | 5 | Deliberate exemption[b] |
| 10038 | Content-Security-Policy not set | Medium | 5 | False positive: nginx error page[c] |
| 10009 | In-page banner information leak | Low | 5 | True positive[c] |
| 10036 | Server header leaks nginx version | Low | 5 | Accepted (hardening) |
| 10035 | Strict-Transport-Security sent twice | Low | 5 | Accepted (hardening)[d] |
| 10015 | Re-examine cache-control directives | Informational | 5 | Not a vulnerability |

[a]ZAP lists at most five instances per alert, so the column may understate the true number. [b]A plain form cannot copy the token cookie into a header without a script; logout revokes the token server-side, so a forced logout is a nuisance that grants no privilege. v2 no longer accepts it. [c]Same five URLs; 10009’s evidence is `nginx/1.30.0` in the body, nginx’s own error page (probably a rate-limit 503), which carries no application headers. 10009 thus reports the same version leak as 10036. [d]Both emitters sent `max-age=15552000`; only nginx added `includeSubDomains`. User agents process only the first header (Hodges et al., 2012, §8.1) and nginx appends after the application, so a browser most probably ignored it. Because the Replacer supplied the cookies, the scan could not test cookie flags, and the CSRF cookie lacked `Secure`.

v2 itself has not been scanned. A rescan (Section 5) would test what changed since the prototype, whose JWT secret was committed to its repository and whose Content-Security-Policy nonce was process-wide.

## 3.10. Controversies: What the Measurements Do and Do Not Show

### 3.10.1. The Earlier Prototype and Its Benchmark

The earlier prototype, v1, ran a Go detector beside a Python service on SQLite with SQLCipher page encryption, timed by the load generator Locust on one macOS workstation. It reported costs for layers its benchmark never exercised. Its detector was never started and no code read the scoring flag, so the step from L2 to L3 was an A/A comparison. L3 to L4 was another: the audit-hashing flag gated nothing, and the workload issued only reads. The TLS step was confounded as well. Kept-alive connections paid the handshake about ten times per run of some 3,000 requests, yet the step cost about 1 ms per request. It also added a rate limiter and a Strict Transport Security header, went through Docker Desktop port forwarding and probably negotiated other cipher suites than v2’s client. It cannot stand for the per-request cost of TLS. Whole-millisecond rounding and three runs per configuration produced the 1.44 ms floor that the prototype’s own report gave. The explanations, never evaluated, came from a model other than the deployed one. Two idle containers shared the host, whose virtual machine had 7.65 GiB of memory. Reanalysed on unrounded means, v1 still resolves its TLS and authentication steps on every endpoint and leaves database encryption unresolved, but that reanalysis is not comparable with v2. Its conclusion that authentication was the only layer worth optimising no longer holds: in v2 the scorer on writes is the largest per-request cost.

#### 3.10.2. Scope and Limits of the v2 Measurements

In T1 reads seldom left shared buffers (Table 3), so the forced-decrypt tier T1b sent part of the read mix to storage; Section 3.5 gives the result and the limits on the L1 to L2 step. T1b ran only the read mix, at 25 requests per second on one worker.

SR-2’s confidentiality excludes the catalogues (Percona, 2026b), where sampled e-mail values were found in plain text (Section 3.3).

#### 3.10.3. Threats to Validity

**Internal validity.** The host was shared, and daemons or other users’ containers could still reach the benchmark’s cores (Section 3.4, ‘Host’). Two negative controls failed: the A/A pair lost write capacity in one of five T2 blocks (Section 3.6), and the T3 read span L2 to L4 failed with four and with eight workers in all three blocks (Section 3.7). Timer cost was measured only at L0, where the fewest spans run. Any part of it that grows with the spans and the longer `Server-Timing` header of higher rungs is folded into every step above L0. The T0 bound on writes, about 0.32 ms per order, exceeds every write step called equivalent. T1 built L4 to L5 on the Isolation Forest, whose slower scorer lies beneath them, so the write verdicts of those steps may not transfer to the deployed LightGBM ladder (Sections 3.4 and 3.5).

**Construct validity.** L2 encrypts every table, so its cost bounds that of encrypting only the sensitive ones. Chain verification (`verify_chain`) is an offline job and was timed apart from the request path: 1,000,000 rows took 6.18 s, about 162,000 rows per second, and the time grew almost linearly with the rows (Table 11). That run used an unencrypted table on a throwaway server, so it is not the cost of verifying the encrypted table. The component microbenchmarks (Table 7) are floors from a tight loop, each from one run with no interval. Most spans hold far more than their primitive. At low load, as shares of the median span, JWT verification is about a fifth of the `jwt` span on reads and the CSRF token match about 15% of the `csrf` span on orders. The rest of those two spans was not broken down. On the same basis the audit hash is about 1% of the `audit` span, the rest being the chain lock and the SQL under it. The LightGBM scorer call is 11% of its `score` span, which also holds the feature-window query, whereas the Isolation Forest model and feature calls are 86% of theirs.

**External validity.** Every v2 load benchmark ran on one bare-metal server with fixed endpoint mixes and synthetic orders, and only T3 used more than one worker. A multi-node, cloud-native deployment would add costs this host never paid: TLS between services, a database across the network, and a service-mesh sidecar beside every pod (Section 2.2).

**Conclusion validity.** The capacities rest on fewer blocks than the latencies: five in T2 against 22 in T1, and three in T3 (Section 3.7). The pilot rule that could have added blocks was calibrated on the negative controls, and only one of their 19 cells is on the write mix. Writes are noisier: the paired 95% interval of the TLS write step, $[-0.205, +0.444]$ ms, implies a paired standard deviation of about 0.73 ms. Across the TLS, pg_tde and audit write steps the implied SD ranges from 0.73 to 0.83 ms, and its $\sqrt{2}$ multiple far exceeds the trigger, so the rule computed on writes would have added blocks. For the TLS and pg_tde write steps, the BCa intervals cross the margin while the paired-$t$ intervals that decide equivalence do not (Table 5). Those two verdicts therefore depend on the parametric choice; a bootstrap equivalence test was not run. The two intervals also part on the headers’ read step and on the timers’ write effect in T0. Last, a 99th percentile in a 60 s sweep window at 25 requests per second rests on roughly the fifteen slowest of 1,500 requests, and near a knee a slowly growing queue may not breach within it.

# 4. Solutions and Recommendations

**Table 19:** Key findings per layer. Low-load steps are paired differences in mean latency from the previous configuration (T1, 22 blocks). Capacity costs are falls in capacity in the sweep (T2): the median over five blocks, with each block’s value in parentheses where they differ, at a 50 ms 99th-percentile objective with one worker. Negative costs are rises.

| Layer (step) | Read step, ms | Write step, ms | Read capacity cost, r/s | Write capacity cost, r/s | Not measured |
|---|---|---|---|---|---|
| Identical repeat, A/A control (L0→L0b) | +0.015, n.s. | +0.046, n.s. | 0 | 0 (1,031[c], 0, 0, 0, 0) | |
| TLS 1.3 (L0→L1) | +0.029, eq. | +0.119, eq.; new connection +1.078, res. | 0 | 0 | Hybrid post-quantum key exchange; connection lifetimes |
| Encryption at rest (L1→L2) | +0.037, eq. | −0.039, eq. | 0 | 0 | Writes under forced decryption |
| LightGBM scorer (L2→L3-GBDT) | −0.028, eq. | +0.492, res., not shown within margin | 0 | 331 (848[c], 331, 331, 331, 331) | Larger model |
| Isolation Forest scorer (L2→L3-IF) | −0.014, eq. | +5.017, res. | 0 | 990 | |
| Audit chain (to L4) | −0.017, eq. | −0.054, eq.[a] | 0 | 0[d] (−517[c], 0, 234, 0, 0) | Chain verification on the encrypted table |
| Security headers (L4→L4.7) | +0.042, eq. | −0.034, eq.[a] | 0 | 234[d] (400[c], 234, 0, 234, 234) | |
| CSRF validation (L4.7→L4.8) | +0.029, eq. | +0.138, eq.[a] | 469[e] (469, 469, 0, 469, 469) | 0 (−166[c], 0, 0, 0, 0) | |
| JWT verification (L4.8→L4.9) | +0.085, res., within margin | +0.004, eq.[a,b] | 0[e] (0, 0, 469, 0, 0) | 0 | |
| Revocation lookup (L4.9→L5) | +0.155, res., within margin | +0.076, eq.[a] | 0 | 0 | |
| Password hashing (Argon2id) | Login only: mean 42.30 ms at L0, hash about 39.17 ms; no step resolved; 32 logins/s at L0 and L5[f] | | | | Hash span inside a login; more workers |

*Note.* eq. = 90% interval inside the equivalence margin of ±0.5 ms (TOST); res. = resolved (paired *t*-test rejects zero, Holm-adjusted for primary steps); n.s. = interval includes zero. The LightGBM row is a secondary contrast without Holm correction. [a] Shaded: measured on the Isolation Forest ladder (T1), whose 5 ms scorer lies under these steps, so their verdicts may not transfer to the deployed LightGBM ladder; the T2 audit step starts from L3-GBDT. [b] Confounded with a change of order booking at the same step. [c] Follows from a block-1 breach of unidentified cause at a rate held in blocks 2 to 5. [d] The 800 to 566 r/s write step falls at the headers in blocks 2, 4 and 5 and at the audit chain in block 3 (Section 3.6). [e] CSRF validation and JWT verification together cost 469 r/s, one grid step, on reads in every block. [f] T1L (12 blocks, 5 logins/s) and T2L (one block, one worker, 500 ms 99th-percentile objective); the hash was timed apart, so its share is an estimate. L0→L1 was inconclusive and the other two login steps equivalent; L0 to L5 cost no capacity on a grid that doubles.

On a comparable service, the scorer, CSRF validation, JWT verification and revocation are where tuning should start (Table 19). That advice holds for one host and one worker, with reused connections, a warm cache for writes and a read mix whose anomaly and explanation endpoints served a few seeded placeholder rows held in memory. Reads were also run under forced decryption (Table 8). Short-lived connections change the priorities: on connections that carry few requests the handshake comes first (Section 3.5). Session resumption, off in every measured configuration, would change that comparison. Connection lifetimes were not measured. Whether more workers move the limit to the audit chain is still open, because the read control failed in all three blocks (Section 3.7).

**Measurement.** A benchmark of layered controls needs an identical-repeat control and gates that prove each layer ran. Here the 19 low-load negative controls all had intervals including zero, while the sweep’s A/A pair lost write capacity in one of five blocks (Section 3.6).

**Scorer choice.** LightGBM was the cheaper scorer, 4.52 ms per order below the Isolation Forest (95% interval 4.27 to 4.83). Its point PR-AUC on synthetic data was higher too, 0.930 against 0.860. The synthetic data do not rank the detectors, though, and on the real pump-and-dump events the two models’ PR-AUC intervals overlap (Section 3.8), so the choice rests on cost and on whether labels exist.

**Cryptographic parameters.** Parameters are spread over four application modules, the nginx configuration and the PostgreSQL build, and a gate checks only the database cipher. One templated configuration file would make each row of Table 4 a single edit.

**External witness for the audit chain.** A truncated chain still verifies and the benchmark’s superuser could disable the edit-blocking triggers (Sections 3.1 and 3.3). Publishing the chain head outside the database, as AWS CloudTrail’s signed digests do (Amazon Web Services, n.d.), narrows the gap to entries since the last head. Older designs close it: Schneier and Kelsey (1999) make entries written before the logging machine is compromised impossible to modify or destroy undetectably. The history trees of Crosby and Wallach (2009) let a logger prove that each later version of the log is consistent with what auditors saw before.

**Explanations.** LightGBM’s attributions matched exact Shapley values yet failed the plausibility check for two of the three patterns (Section 3.8). They were tested only offline, on synthetic alerts with three test events, and the measured service computes none. Before anyone relies on them, explanations should be checked against the patterns they are meant to reveal and tested with analysts (Section 5).

## 5. Future Research Directions

**Unfinished tiers.** Adding L1, L4.7, L4.8 and L4.9 to the four- and eight-worker tier, with L3-GBDT on reads, would make its steps single layers, and L3-GBDT on reads would split the span in which the L2 to L4 control failed (Section 3.7). A low-load rerun on LightGBM with spread order booking would replace the Isolation Forest write ladder. The forced-decrypt tier covered only the read mix on one worker (Table 8), so its write mix is still to be run, and page decryption has no microbenchmark of its own. Login capacity comes from one block on a grid that doubles; more blocks and a finer grid between 32 and about 48 logins per second would place the limit (Table 12). Chain verification was timed on an unencrypted table (Table 11), and the encrypted table is still to be timed. A larger LightGBM model, planned so that model size is not mistaken for security cost, was never built. Near the knees, a finer rate grid would resolve capacity costs below one $\sqrt{2}$ step.

**Real data.** The first real-data result covers one abuse pattern on one exchange. Its models were fitted on the larger Bristol list (Clough & Edwards, 2023) and tested on announced pump-and-dump events from the verified list of La Morgia et al. (2023), from Sapienza University of Rome (Table 16). Other asset classes remain, and so does the full-day test file, where positives are 0.19% of rows, in place of the matched negatives behind the precision figures. The Université Libre de Bruxelles (ULB) credit-card set (Dal Pozzolo et al., 2015) and the Bank Account Fraud (BAF) suite (Jesus et al., 2022) would test outside market abuse whether supervised models rank windows better than unsupervised ones.

Analysts should be tested reviewing alerts with and without attributions before the explanations are relied on (Belton et al., 2025) or used to support duties to explain automated decisions (Information Commissioner’s Office & The Alan Turing Institute, 2020).

**Security of v2.** The scan should be rerun, this time on v2 and with valid CSRF tokens (Section 3.9). Hybrid post-quantum key exchange (X25519MLKEM768) should be timed on kept-alive and new connections, as should the session redesign that the size of ML-DSA-65 tokens forces. Storage would gain from authenticated page encryption, since `pg_tde` has no per-page integrity check.

## 6. Conclusion

On one bare-metal host at low load, scoring added 5.02 ms to an order with the scikit-learn Isolation Forest and about 0.5 ms with LightGBM, JWT verification added 0.085 ms to a read and revocation added 0.155 ms. A new TLS connection cost 1.08 ms. Every other read and order step, including warm-cache encryption, was equivalent to zero within ±0.5 ms, a margin of 38% of the 1.31 ms bare read (Sections 3.4.1, 3.5 and 3.10.3).

Each security step on the read and order paths cost less than one LightGBM scoring call on an order: apart from the handshake, which a reused connection pays once, no step’s mean reached the scorer’s 0.49 ms. Under load, with one worker and a 50 ms objective, the medians of five sweep blocks put every capacity loss in a scorer, CSRF validation or the security headers (Section 3.6).

The scorer, CSRF validation and the token checks are the first places to tune on a comparable service at similar load, with reused connections. Where clients open short-lived connections without session resumption, the handshake comes first. Forcing part of the read mix to fetch and decrypt pages left the encryption step equivalent within ±0.5 ms (Table 8). The explanations are not yet fit to guide analysts: in the single test event of each of two abuse patterns, LightGBM’s attributions never ranked an expected feature first. Detection itself is unsettled: on synthetic data with three test events, LightGBM reached a precision-recall area of 0.930, but its bootstrap spread of 0.75 to 1.00 overlaps every other detector’s (Table 14). On 318 real pump-and-dump events from a list not used for fitting, the intervals of that area separate three groups of detectors, yet precision at an assumed 0.1% prevalence is about 0.02 at best (Table 16). Other hosts, every configuration with more workers, cold-cache writes, other asset classes and analysts reviewing alerts remain to be tested (Section 5).

## Key Terms and Definitions

**Audit-Log Hash Chain:** An append-only record in which each entry stores a hash of its contents and of the previous entry, so editing an earlier entry breaks every later link.

**Buffer Miss:** A page request that the database’s shared buffers cannot serve, so the page is read from outside them; with Transparent Data Encryption that is when a page is decrypted.

**Capacity:** The highest offered rate on the tested grid at which a configuration keeps 99th-percentile latency at or below 50 ms with no dropped iterations or failed requests and no worker restart, every lower rate also passing. It is reported as the median over five blocks with one worker and as the median over three blocks with four or eight.

**Equivalence Test (TOST):** Two one-sided tests of whether a difference lies inside a stated margin, here ±0.5 ms, instead of whether it is zero. Passing both supports, at the 5% level, a difference inside the margin; it does not say where inside the margin the difference lies.

**Isolation Forest:** An unsupervised anomaly detector that splits data on random features and thresholds and scores points isolated after few splits as unusual.

**Percentile Latency (p95, p99):** The response time within which 95% or 99% of requests complete.

**Post-Quantum Cryptography (PQC):** Public-key algorithms meant to resist attackers with large quantum computers, such as the lattice-based and hash-based schemes NIST standardised in 2024.

**Resolved Step:** A difference between adjacent configurations that a paired test separates from zero. A step that is not resolved may still be real.

**Security Overhead:** The extra latency, lost capacity or resource use that a security control causes compared with the same system without it.

**STRIDE:** A threat-modelling checklist that sorts threats into six classes: Spoofing, Tampering, Repudiation, Information disclosure, Denial of service and Elevation of privilege.

**Transparent Data Encryption (TDE):** Encryption by the database storage engine as pages move to and from disk; data in memory stays plaintext, so the cost falls on cache misses and writes.

## Appendix A. Configuration Listings

**Listing A1.** nginx (excerpt).

```
limit_req_zone $binary_remote_addr zone=api:10m rate=10000r/s;
limit_req_status 429;
upstream app { server 127.0.0.1:8000; keepalive 64; }
server {
    listen 127.0.0.1:443 ssl;                        # L0: port 80, no ssl_* lines
    ssl_certificate     /etc/nginx/certs/server.crt; # ECDSA P-256
    ssl_certificate_key /etc/nginx/certs/server.key;
    ssl_protocols TLSv1.3;
    ssl_conf_command Ciphersuites TLS_AES_256_GCM_SHA384:
        TLS_CHACHA20_POLY1305_SHA256:TLS_AES_128_GCM_SHA256;
    ssl_ecdh_curve X25519:secp384r1;   # hybrid PQ, not measured: X25519MLKEM768:X25519:secp384r1
    ssl_prefer_server_ciphers off;
    ssl_session_tickets off;
    limit_req zone=api burst=2000 nodelay;
    add_header Strict-Transport-Security "max-age=15552000; includeSubDomains" always;
    location / { proxy_pass http://app; proxy_http_version 1.1;
                 proxy_set_header Connection ""; }
}
```

**Listing A2.** PostgreSQL and pg_tde.

```
# initdb (both builds): --data-checksums
shared_preload_libraries = 'pg_tde,pg_stat_statements'
pg_tde.cipher = aes_256
pg_tde.wal_encrypt = off         # 'on' at L2 and above
fsync = on   synchronous_commit = on   full_page_writes = on
shared_buffers = 8GB   work_mem = 16MB   io_method = sync   jit = off
listen_addresses = ''            # Unix-domain socket only
default_transaction_isolation = 'read committed'
# encrypted build only, before the schema and any row:
SELECT pg_tde_add_global_key_provider_file('bench-file', '/run/pgtde/keyring.per');
SELECT pg_tde_create_key_using_global_key_provider('bench-principal', 'bench-file');
SELECT pg_tde_set_key_using_global_key_provider('bench-principal', 'bench-file');
SELECT pg_tde_create_key_using_global_key_provider('bench-server', 'bench-file');
SELECT pg_tde_set_server_key_using_global_key_provider('bench-server', 'bench-file');
ALTER DATABASE bench SET default_table_access_method = 'tde_heap';
-- restart with pg_tde.wal_encrypt = on
# schema (both builds):
ALTER TABLE users ALTER COLUMN email SET STATISTICS 0,
                  ALTER COLUMN pwhash SET STATISTICS 0;
```

**Listing A3.** Software versions.

```
nginx 1.30.6 (Alpine), built with OpenSSL 3.5.8, running with OpenSSL 3.5.9
Percona Server for PostgreSQL 18.6.1 (PostgreSQL 18.6), pg_tde 2.2.2
CPython 3.12.15, uvicorn 0.39.0, FastAPI 0.128.8, Starlette 0.52.1, pydantic 2.12.5
psycopg 3.3.3, psycopg_pool 3.3.3, PyJWT 2.12.1, argon2-cffi 25.1.0, starlette-csrf 3.0.0
LightGBM 4.7.0, scikit-learn 1.8.0, NumPy 2.3.4, joblib 1.5.2, k6 1.8.2 (grafana/k6)
```

**Listing A4.** Model configurations. The contamination `c` is `"auto"` on the synthetic set and moves only scikit-learn’s `offset_`, so scores and thresholds do not depend on it.

```
# iforest: all training rows, no labels
IsolationForest(n_estimators=100, max_samples=256, contamination=c, random_state=42)
# lof: normal training rows, at most 20,000 (fixed-seed subsample)
StandardScaler + LocalOutlierFactor(n_neighbors=20, novelty=True, contamination=c)
# ocsvm: normal training rows, at most 20,000
StandardScaler + OneClassSVM(kernel="rbf", nu=0.01)
# lightgbm: labelled training rows; early stopping on the grouped validation fold
LGBMClassifier(n_estimators=300, num_leaves=31, learning_rate=0.05, min_child_samples=20,
               scale_pos_weight=neg/pos, n_jobs=1, deterministic=True)
#   early stopping: 30 rounds without a gain in average precision
# rf: labelled training rows; reference only, never scored inline
RandomForestClassifier(n_estimators=300, class_weight="balanced", random_state=42)
```